\documentclass[journal]{IEEEtran}

\usepackage{cite}
\usepackage{amsmath,amssymb,amsfonts}
\usepackage{graphicx}
\usepackage{booktabs}
\usepackage{multirow}
\usepackage{array}
\usepackage{xurl}
\usepackage{hyperref}
\usepackage{xcolor}
\usepackage{microtype}
\usepackage{dblfloatfix}

\hypersetup{
  colorlinks=true,
  linkcolor=blue!60!black,
  citecolor=blue!60!black,
  urlcolor=blue!60!black
}

\begin{document}
\bstctlcite{IEEEexample:BSTcontrol}

\title{Evaluating Resting-State EEG Foundation Models for Psychiatric Classification: Clinical Specificity, Cohort Composition, and Zero-Shot Cross-Site Transfer}

\author{Jasmeet~Singh~Bindra and Siddharth~Panwar%
\thanks{This work received no specific grant from funding agencies in the public, commercial, or not-for-profit sectors.}%
\thanks{J. S. Bindra (corresponding author) is with the Indian Knowledge Systems and Mental Health Applications Centre, Indian Institute of Technology Mandi, Kamand, Mandi, Himachal Pradesh 175075, India.}%
\thanks{S. Panwar is with the School of Computing and Electrical Engineering, Indian Institute of Technology Mandi, Kamand, Mandi, Himachal Pradesh 175075, India.}%
\thanks{Supplementary material is included at the end of this document.}}

\markboth{Preprint}%
{Bindra and Panwar: Evaluating Resting-State EEG Foundation Models for Psychiatric Classification}

\maketitle

\begin{abstract}
Pretrained electroencephalography (EEG) foundation models achieve high single-center accuracy, yet their psychiatric specificity and cross-site generalization remain insufficiently characterized. We evaluated 21 core EEG classifiers spanning spectral baselines, Riemannian geometry, scratch deep networks, and seven EEG foundation models across 968 participants from four countries. On TDBRAIN release 3.1 ($N=736$, 1,472 recordings), we benchmarked eight tasks under subject-disjoint cross-validation covering major depressive disorder (MDD) and attention-deficit/hyperactivity disorder (ADHD) case--control classification, matched differential diagnosis, and repetitive transcranial magnetic stimulation (rTMS) prognosis, alongside 19-channel transfer to held-out cohorts from Malaysia, China, and the United States ($N=232$). Several families reached high primary MDD vs. control area under the receiver operating characteristic curve (AUROC; up to 0.923 for filter-bank Riemannian geometry and 0.843 for REVE), yet MDD-trained models separated original from release 3.1 healthy controls alone (up to 0.863, $p<10^{-16}$), while five EEG-derived signal-quality features reached 0.738. Across all four within-clinic tasks, eyes-closed EEG models stayed near chance (0.427--0.591), and nested stacking across six representative models yielded no statistically supported gain over clinical covariates. Externally, internal rankings did not reliably predict three-country generalization: filter-bank Riemannian geometry dropped from 0.878 to 0.401, whereas LaBraM (no documented overlap) transferred modestly across all three sites (mean 0.638). Size-matched retraining ($N=216$) showed that replacing original with release 3.1 controls raised internal AUROC while lowering external AUROC across five classifiers. These findings emphasize evaluating clinical specificity and control-cohort provenance alongside external generalization.
\end{abstract}


\section{Introduction}
\IEEEPARstart{R}{esting-state} scalp electroencephalography (EEG) is a non-invasive, low-cost modality widely studied for psychiatric diagnosis and treatment stratification in major depressive disorder (MDD) and attention-deficit/hyperactivity disorder (ADHD) \cite{newson2019review,wu2020natbiotech,arns2022biopsych}. Recently, self-supervised EEG foundation models pretrained on thousands of hours have shifted biosignal decoding from compact convolutional networks toward general-purpose neural encoders \cite{jiang2024labram,wang2024eegpt,wang2025cbramod,elouahidi2025reve,doner2025luna,wang2025eegmamba,sukhbaatar2025singlem}. When fine-tuned on single-center clinical archives, these encoders frequently yield high binary case--control accuracy, prompting interest in clinical translation.

In clinical psychiatry, however, separating patients from healthy volunteers rarely mirrors routine care. Decision support instead requires models that distinguish among clinical disorders (differential diagnosis), relate to symptom severity, predict treatment outcomes such as repetitive transcranial magnetic stimulation (rTMS) response, and transfer reliably across centers with distinct hardware and protocols \cite{widge2019eeg,krepel2018nonreplication,varoquaux2022machine}. In medical AI, high single-site case--control performance frequently reflects non-biological shortcuts, including demographic skew, scanner signatures, or cohort-composition differences between patient clinics and control groups \cite{geirhos2020shortcut,degrave2021ai,snoek2019confounds}. Three core questions therefore remain open for EEG foundation models: (1) how strongly single-center psychiatric case--control scores depend on cohort composition and control-cohort provenance; (2) whether foundation models, Riemannian classifiers, or deep networks trained from scratch retain accuracy on within-clinic differential diagnosis and rTMS prognosis; and (3) whether internal cross-validation performance rankings predict zero-shot generalization across held-out external datasets.

We address these questions across 968 unique participants from four countries: TDBRAIN release 3.1 from the Netherlands ($N=736$) \cite{vandijk2022tdbrain} and three independent depression cohorts from Malaysia ($N=58$) \cite{mumtaz2017mdd,mumtaz2016data,mumtaz2018diag}, China ($N=53$) \cite{cai2022modma}, and the United States ($N=121$) \cite{cavanagh2019depression}. Under harmonized preprocessing of the released EEG recordings and subject-disjoint evaluation across 21 core EEG classifiers (case--control AUROCs spanning 0.52--0.93), our methodological contributions are:
\begin{itemize}
\setlength{\itemsep}{0.5pt}\setlength{\parskip}{0pt}
\item \textit{Within-clinic specificity evaluation:} We pair four psychiatric case--control splits with matched differential diagnostic and rTMS prognostic tasks, baseline clinical covariates, calibration metrics, and symptom-severity correlations.
\item \textit{Control-cohort provenance analysis:} We assess sensitivity of single-center accuracy via control-group stratification, EEG-derived non-spectral signal-quality baselines, and size-matched provenance-controlled retraining across model families.
\item \textit{Harmonized multi-country generalization benchmark:} We separate source-only direct zero-shot transfer (11 configurations) from transductive unsupervised recentering (2 baselines) across three held-out external datasets with paired bootstrap inference.
\item \textit{Evaluation of amplitude sensitivity and spectral characteristics:} We combine cross-site univariate spectral analysis with trace-normalized Riemannian covariances and controlled amplitude-perturbation experiments to separate global gain effects from broader cohort-dependent covariance differences.
\end{itemize}

\begin{table*}[t]
\centering
\caption{Comparison of Recent EEG Foundation Model and Clinical EEG Evaluation Studies (2024--2026) With the Present Benchmark}
\label{tab:lit_comp}
\setlength{\tabcolsep}{3.6pt}
\renewcommand{\arraystretch}{0.92}
\scriptsize
\begin{tabular}{@{}p{2.35cm}p{2.00cm}p{2.45cm}cccccc@{}}
\toprule
Study & Primary Focus & Evaluated Models & Clin. Diff. & rTMS Prog. & Cohort Prov. & Signal-QC & Zero-Shot Ext. & Pretrain Scope \\
\midrule
LaBraM \cite{jiang2024labram} (2024) & VQ spectral EEG-FM & LaBraM + DL baselines & --- & --- & --- & --- & --- & Excl. TUAB/V \\
EEGPT \cite{wang2024eegpt} (2024) & Masked EEG transformer & EEGPT + 4 baselines & --- & --- & --- & --- & --- & Mixed corpus \\
CBraMod \cite{wang2025cbramod} (2025) & Criss-cross EEG-FM & CBraMod + 6 baselines & --- & --- & --- & --- & --- & TUEG only \\
REVE \cite{elouahidi2025reve} (2025) & 4D-PE 92-dataset FM & REVE + 5 FMs & --- & --- & --- & --- & --- & Incl. TDBRAIN \\
LUNA \cite{doner2025luna} (2025) & Topology-agnostic FM & LUNA + 4 FMs & --- & --- & --- & --- & --- & TUEG + Siena \\
ADformer \cite{wang2025adformer} (2026) & Dementia transformer & ADformer + 10 DL & Multi-dx & --- & --- & --- & --- & Scratch only \\
SingLEM \cite{sukhbaatar2025singlem} (2026) & Single-ch EEG-FM & SingLEM + 5 FMs & --- & --- & --- & --- & LOSO only & Leakage-ctrl \\
FetalSleepNet \cite{tang2026fetalsleepnet} (2026) & Spectral DA transfer & Sleep CNN + DA & --- & --- & --- & --- & Cross-sp. & Adult sleep \\
\midrule
\textbf{Present Study} & \textbf{Psychiatric EEG-FM} & \textbf{21 EEG models (7 FMs, 4 Riem., 4 DL, 6 ML)} & \textbf{2 tasks} & \textbf{2 tasks} & \textbf{Strat.+Retrain} & \textbf{5 feat.} & \textbf{3 sites} & \textbf{Mapped} \\
\bottomrule
\multicolumn{9}{l}{\scriptsize *Dashes (---) indicate evaluation dimensions or clinical endpoints not assessed in the original study.}
\end{tabular}
\end{table*}

\section{Related Work}
\subsection{Self-Supervised EEG Foundation Models}
Early deep EEG classifiers relied on compact supervised architectures trained from scratch, such as EEGNet \cite{lawhern2018eegnet}, TSception \cite{ding2023tsception}, EEGConformer \cite{song2023eegconformer}, and Medformer \cite{wang2024medformer}, which exhibit high cross-subject variance on modest clinical cohorts \cite{roy2019deep}. Self-supervised foundation models address label scarcity by pretraining shared encoders across large unlabeled archives. Following contrastive pretraining in BENDR \cite{kostas2021bendr} and cross-biosignal tokenization in BIOT \cite{yang2023biot}, recent models diverge markedly in inductive bias and pretraining scope. LaBraM trains a vector-quantized tokenizer to reconstruct local Fourier amplitude and phase spectra across 2,535 h of heterogeneous BCI and clinical EEG while excluding TUAB and TUEV \cite{jiang2024labram}. EEGPT aligns masked spatio-temporal representations across mixed corpora \cite{wang2024eegpt}. CBraMod introduces spatial--temporal criss-cross attention pretrained strictly on 27,000 h of TUEG \cite{wang2025cbramod}, while EEGMamba adopts bidirectional state-space modeling \cite{wang2025eegmamba}. To support heterogeneous electrode layouts without fixed-montage assumptions, LUNA compresses arbitrary channel arrays into topology-agnostic latent queries across 21,000 h of TUEG and Siena \cite{doner2025luna}, SingLEM encodes individual channels across 71 datasets under leakage-controlled leave-one-subject-out evaluation \cite{sukhbaatar2025singlem}, and REVE scales 4D positional masked autoencoding to $>$60,000 h across 92 datasets, including earlier TDBRAIN releases and supervised downstream evaluation on Mumtaz \cite{elouahidi2025reve}. Despite rapid architectural progress, psychiatric benchmarks remain centered on single-cohort accuracy (Table~\ref{tab:lit_comp}).

\subsection{Riemannian Geometry, Psychiatric EEG, and Shortcuts}
Covariance classification on the symmetric positive-definite (SPD) manifold offers a low-variance, sample-efficient resting-state EEG baseline \cite{barachant2012riemann,sabbagh2020riemann,engemann2022reusable}, while transductive unsupervised Riemannian Procrustes recentering aligns target covariance means without target labels \cite{rodrigues2019rpa}. In depression EEG research, within-dataset functional-connectivity, deep time-series, and periodic/aperiodic spectral studies report high single-center accuracy on archives such as Mumtaz, MODMA, and \texttt{ds003478} \cite{mumtaz2017mdd,mumtaz2018diag,cai2022modma,cavanagh2019depression,rafiei2022mdd,zandbagleh2024aperiodic,newson2019review}, and resting-state signatures have been proposed for antidepressant or rTMS stratification \cite{wu2020natbiotech,arns2022biopsych}. However, source-only cross-site validation remains uncommon, and meta-analyses and independent replication studies repeatedly document weak out-of-sample generalization across clinical centers \cite{widge2019eeg,krepel2018nonreplication}. Crucially, few studies benchmark modern EEG foundation models against Riemannian and classical baselines under harmonized preprocessing across both within-clinic specificity and multi-country zero-shot regimes, leaving the relative roles of representation pretraining, cohort composition, and domain shift unresolved. Clinical EEG studies likewise note harder multi-disorder separation in ADformer \cite{wang2025adformer}, spectral-mismatch failure without equalization in FetalSleepNet \cite{tang2026fetalsleepnet}, and reliance on physiological temporal structure in L-SeqSleepNet \cite{phan2023lseqsleepnet}, paralleling acquisition-shortcut findings across medical AI \cite{geirhos2020shortcut,degrave2021ai,snoek2019confounds,varoquaux2022machine}.

\section{Materials and Methods}
\begin{figure*}[t]
\centering
\includegraphics[width=0.73\textwidth]{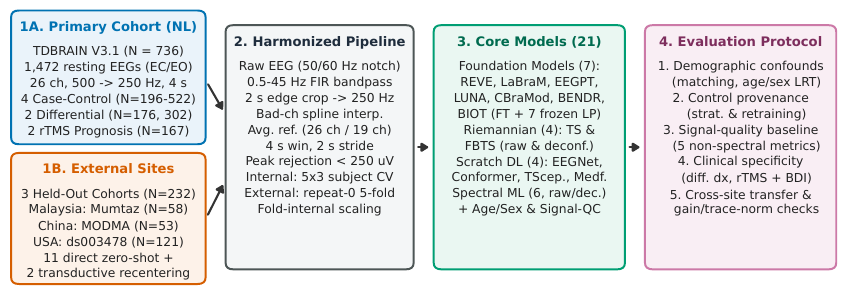}
\caption{Overview of the multi-site experimental protocol spanning 968 unique participants across four countries, harmonized raw-EEG preprocessing, 21 core EEG classifiers across four algorithmic families (plus demographic, signal-quality, and linear-probing evaluations), and five validation axes.}
\label{fig:pipeline}
\end{figure*}

\subsection{Datasets and Clinical Cohorts}
All analyses use de-identified EEG archives whose original collections obtained institutional ethics approval and informed consent \cite{vandijk2022tdbrain,mumtaz2017mdd,mumtaz2016data,mumtaz2018diag,cai2022modma,cavanagh2019depression} (Fig.~\ref{fig:pipeline}; complete inclusion rules, data-integrity checks, and demographics in Supplementary Section~S-I).

\subsubsection{Primary Archive (TDBRAIN Release 3.1, Netherlands)}
TDBRAIN release 3.1 provides 26-channel 500 Hz BDF recordings during 2-min eyes-closed (EC) and eyes-open (EO) rest with formal diagnoses and rTMS outcomes \cite{vandijk2022tdbrain}, adding 128 new healthy controls (\texttt{sub-87958013}--\texttt{sub-87971381}) alongside 47 earlier-release controls (\texttt{sub-87974617} onward, where clinical cohorts reside). Across 736 participants (1,472 eligible recordings), we constructed eight cohorts: (1) \textit{Primary MDD vs. HC} ($N=344$: 169 formal MDD vs. 175 HC); (2) \textit{Matched MDD vs. HC} ($N=240$: 1:1 exact sex, $\pm 2$ yr Hungarian age-matched); (3) \textit{Expanded MDD vs. HC} ($N=522$: 347 formal/indication MDD vs. 175 HC); (4) \textit{Matched ADHD vs. HC} ($N=196$: 98/98); (5) \textit{Matched MDD vs. ADHD} ($N=176$: 88/88); (6) \textit{Matched MDD vs. Other Clinical Conditions} ($N=302$: 151 MDD vs. 151 matched non-MDD patients spanning ADHD, tinnitus, insomnia, OCD, Parkinson's disease, chronic pain, and burnout); (7) \textit{rTMS Response} ($N=167$: 98 responders with $\ge 50\%$ Beck Depression Inventory-II [BDI-II] reduction vs. 69 non-responders); and (8) \textit{rTMS Remission} ($N=167$: 81 remitters with post-treatment BDI-II $\le 13$ vs. 86 non-remitters; baseline BDI-II available for all 167).

\subsubsection{External Cross-Site Cohorts ($N=232$, Three Countries)}
Harmonized preprocessing was applied without target labels or tuning to \textit{Malaysia (Mumtaz, $N=58$/64 complete EC EDFs; unique cohort-qualified IDs)}: 30 DSM-IV MDD vs. 28 HCs (19-ch 256 Hz) \cite{mumtaz2017mdd,mumtaz2016data,mumtaz2018diag}; \textit{China (MODMA, $N=53$)}: 24 DSM-IV MDD vs. 29 HCs (128-ch 250 Hz HydroCel mapped to 19 10--20 sites) \cite{cai2022modma,russell2005geodesic}; and \textit{USA (\texttt{ds003478}, $N=121$/122, excluding \texttt{sub-038}; \texttt{run-01} EC)}: 46 elevated-symptom (BDI $\ge 13$ in \texttt{participants.tsv}) vs. 75 low-symptom (BDI $\le 7$) college-age subjects (500 Hz EEGLAB) \cite{cavanagh2019depression}.

\subsection{Harmonized Preprocessing, Models, and Statistical Protocol}
Harmonized preprocessing in MNE-Python 1.13.2 \cite{gramfort2013mne} applied local mains notch (50/100 Hz NL/MY/CN; 60/120 Hz US), 0.5--45 Hz FIR bandpass, 2 s edge cropping, OLS EOG regression on 26-ch TDBRAIN \cite{gratton1983eog}, spherical-spline bad-channel interpolation (mean 0.02 ch/recording externally), common average referencing (26 ch internally; shared 19-ch 10--20 externally), 250 Hz resampling, and 4 s windowing (2 s stride, $<250$ $\mu$V peak-to-peak), yielding 19,232 (TDBRAIN; median 57, IQR 56--57/subject), 8,273 (Mumtaz), 6,550 (MODMA), and 14,584 (\texttt{ds003478}) windows (7--10 $\mu$V robust SD).

We evaluated 21 core EEG classifiers across all eight internal cohorts, plus Age + Sex, two signal-quality baselines, and seven frozen linear-probing (LP) variants on primary/matched MDD vs. HC (29 rows in Table~S2; full hyperparameters, Braindecode 1.8.1 checkpoint IDs, and Model $\times$ 4-Dataset Pretraining Exposure Matrix in Section~S-I and Tables~S1--S1B): (i) \textit{Classical Spectral ML (6):} L2 LR, RF, and XGBoost on 265 Welch features (195 on 19 ch: $\log_{10}$ absolute/relative band powers, frontal alpha asymmetries, theta/beta ratios, and individual alpha peak frequency), raw and fold-internally residualized \cite{snoek2019confounds}; (ii) \textit{Riemannian Geometry (4):} Ledoit--Wolf \cite{ledoit2004shrinkage} window covariances averaged on the SPD manifold and tangent-projected at the training Karcher mean \cite{barachant2012riemann} with nested L2 LR for broadband (Riemann-TS) and five-band filter-bank (Riemann-FBTS) inputs (raw/residualized); (iii) \textit{Deep Networks From Scratch (4):} EEGNet \cite{lawhern2018eegnet}, TSception \cite{ding2023tsception}, EEGConformer \cite{song2023eegconformer}, and Medformer \cite{wang2024medformer}; and (iv) \textit{EEG Foundation Models (7):} official pretrained backbones via Braindecode 1.8.1 \cite{schirrmeister2017deep} for LaBraM \cite{jiang2024labram}, CBraMod \cite{wang2025cbramod}, BIOT \cite{yang2023biot}, EEGPT \cite{wang2024eegpt}, BENDR encoder-only \cite{kostas2021bendr}, REVE-base \cite{elouahidi2025reve}, and LUNA-base \cite{doner2025luna} (end-to-end FT and frozen LP).

Internal validation used subject-disjoint 5-fold $\times$ 3-repeat CV (15 folds) with subject-level probability averaging, Nadeau--Bengio tests \cite{nadeau2003inference}, DeLong comparisons \cite{delong1988comparing}, exploratory 1-df age/sex LRTs, and strictly nested clinical+EEG rTMS stacking (\texttt{Age+Sex+BDI\_pre+EEG}, inner cross-fitting strictly within each outer training partition) with paired subject bootstrap 95\% CIs. Control-cohort provenance was assessed via stratification (original $n=47$ vs. release 3.1 $n=128$ controls), size-matched retraining ($N=216$: 169 MDD + 47 original vs. three random 47-subject release 3.1 control subsamples across five models), and a five-feature EEG-derived signal-quality baseline (plus season). Externally, 11 \textit{direct zero-shot} 19-ch configurations trained on TDBRAIN repeat-0 folds were contrasted with 2 \textit{transductive unsupervised} target-site Karcher recentering baselines (+Rec.) \cite{rodrigues2019rpa}, Holm-adjusted paired 5,000-resample three-site bootstrap $\Delta\text{AUROC}$ tests, trace-normalized Riemannian covariances ($\tilde{C}=C/\text{tr}(C)$), and exploratory Fold-0 gain perturbations ($a\in[0.5,2.0]$; asymmetric $a_{\text{MDD}}=0.5, a_{\text{HC}}=1.0$; protocols in Section~S-I).

\section{Results}
\subsection{Case--Control Accuracy Versus Within-Clinic Specificity}
\begin{figure*}[t]
\centering
\includegraphics[width=0.73\textwidth]{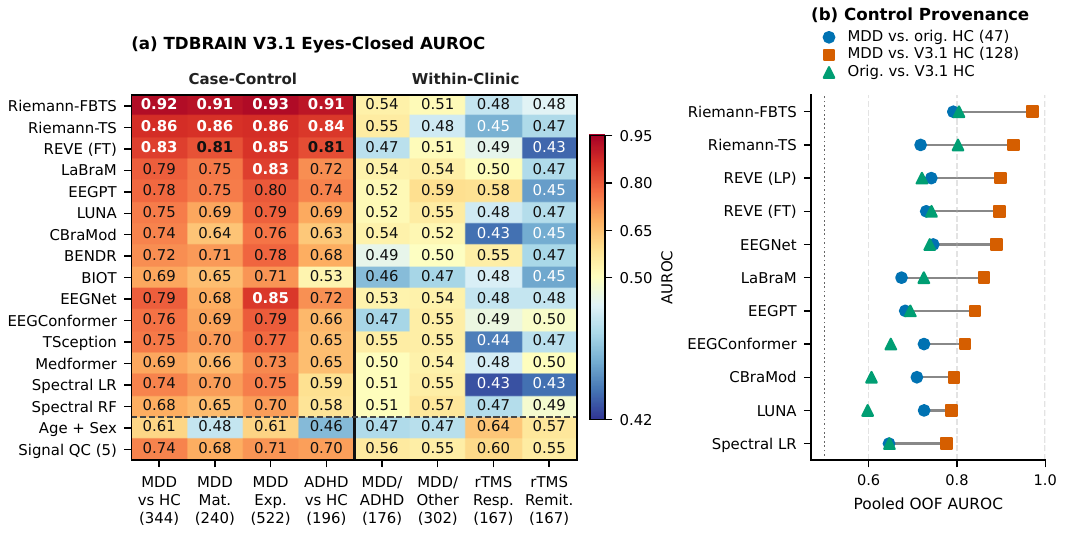}
\caption{(a) Subject-level eyes-closed AUROC (5-fold $\times$ 3 repeats; diverging color scale centered at 0.50) across 15 unresidualized core EEG classifiers, Age + Sex, and Signal QC (full 29-model matrix in Table~S2). (b) Control-cohort provenance stratification on primary MDD vs. HC pooled out-of-fold predictions showing systematically higher AUROC against release 3.1 controls ($n=128$) than original controls ($n=47$) and strong separation between healthy control groups alone.}
\label{fig:cohorts_prov}
\end{figure*}

\begin{table*}[t]
\centering
\caption{Eyes-Closed Subject-Level AUROC (Mean $\pm$ SD, 15 Folds) Across All Eight TDBRAIN Release 3.1 Cohorts (Full 29-Model Breakdown in Table~S2)}
\label{tab:tdbrain_master}
\setlength{\tabcolsep}{3.2pt}
\renewcommand{\arraystretch}{0.92}
\scriptsize
\begin{tabular}{@{}llcccc|cccc@{}}
\toprule
& & \multicolumn{4}{c|}{\textbf{Case--Control Tasks}} & \multicolumn{4}{c}{\textbf{Within-Clinic Tasks}} \\
Model & Family & MDD vs. HC & MDD Matched & MDD Exp. & ADHD vs. HC & MDD vs. ADHD & MDD vs. Other & rTMS Resp. & rTMS Remit. \\
 & & ($N=344$) & ($N=240$) & ($N=522$) & ($N=196$) & ($N=176$) & ($N=302$) & ($N=167$) & ($N=167$) \\
\midrule
Riemann-FBTS & Riem. & \textbf{0.923 $\pm$ 0.024} & \textbf{0.914 $\pm$ 0.040} & \textbf{0.927 $\pm$ 0.029} & \textbf{0.905 $\pm$ 0.040} & 0.541 $\pm$ 0.082 & 0.512 $\pm$ 0.068 & 0.476 $\pm$ 0.080 & 0.485 $\pm$ 0.096 \\
Riemann-TS & Riem. & 0.864 $\pm$ 0.028 & 0.856 $\pm$ 0.049 & 0.865 $\pm$ 0.038 & 0.845 $\pm$ 0.064 & \textbf{0.553 $\pm$ 0.081} & 0.479 $\pm$ 0.056 & 0.454 $\pm$ 0.095 & 0.469 $\pm$ 0.097 \\
REVE (LP) & FM & 0.843 $\pm$ 0.049 & 0.803 $\pm$ 0.053 & --- & --- & --- & --- & --- & --- \\
REVE (FT) & FM & 0.835 $\pm$ 0.052 & 0.807 $\pm$ 0.046 & 0.852 $\pm$ 0.031 & 0.813 $\pm$ 0.041 & 0.473 $\pm$ 0.072 & 0.510 $\pm$ 0.061 & 0.487 $\pm$ 0.073 & 0.433 $\pm$ 0.107 \\
LaBraM & FM & 0.791 $\pm$ 0.055 & 0.752 $\pm$ 0.071 & 0.835 $\pm$ 0.035 & 0.723 $\pm$ 0.065 & 0.538 $\pm$ 0.101 & 0.544 $\pm$ 0.068 & 0.504 $\pm$ 0.055 & 0.470 $\pm$ 0.079 \\
EEGNet & DL & 0.789 $\pm$ 0.060 & 0.676 $\pm$ 0.118 & 0.847 $\pm$ 0.043 & 0.720 $\pm$ 0.084 & 0.534 $\pm$ 0.084 & 0.537 $\pm$ 0.071 & 0.476 $\pm$ 0.088 & 0.476 $\pm$ 0.118 \\
EEGPT & FM & 0.777 $\pm$ 0.043 & 0.748 $\pm$ 0.064 & 0.797 $\pm$ 0.040 & 0.738 $\pm$ 0.079 & 0.516 $\pm$ 0.099 & \textbf{0.591 $\pm$ 0.085} & 0.584 $\pm$ 0.078 & 0.448 $\pm$ 0.089 \\
EEGConformer & DL & 0.761 $\pm$ 0.050 & 0.693 $\pm$ 0.080 & 0.793 $\pm$ 0.058 & 0.659 $\pm$ 0.075 & 0.467 $\pm$ 0.086 & 0.548 $\pm$ 0.085 & 0.490 $\pm$ 0.078 & 0.497 $\pm$ 0.090 \\
LUNA & FM & 0.749 $\pm$ 0.055 & 0.688 $\pm$ 0.063 & 0.788 $\pm$ 0.047 & 0.686 $\pm$ 0.060 & 0.516 $\pm$ 0.091 & 0.553 $\pm$ 0.047 & 0.479 $\pm$ 0.073 & 0.471 $\pm$ 0.084 \\
Spectral LR & Class. & 0.739 $\pm$ 0.046 & 0.703 $\pm$ 0.070 & 0.746 $\pm$ 0.049 & 0.586 $\pm$ 0.065 & 0.506 $\pm$ 0.076 & 0.547 $\pm$ 0.062 & 0.427 $\pm$ 0.092 & 0.435 $\pm$ 0.080 \\
CBraMod & FM & 0.736 $\pm$ 0.054 & 0.640 $\pm$ 0.060 & 0.758 $\pm$ 0.040 & 0.631 $\pm$ 0.072 & 0.536 $\pm$ 0.081 & 0.522 $\pm$ 0.065 & 0.435 $\pm$ 0.065 & 0.452 $\pm$ 0.090 \\
BENDR & FM & 0.723 $\pm$ 0.070 & 0.707 $\pm$ 0.089 & 0.778 $\pm$ 0.059 & 0.678 $\pm$ 0.070 & 0.488 $\pm$ 0.088 & 0.499 $\pm$ 0.071 & 0.548 $\pm$ 0.070 & 0.468 $\pm$ 0.129 \\
BIOT & FM & 0.689 $\pm$ 0.043 & 0.649 $\pm$ 0.098 & 0.713 $\pm$ 0.043 & 0.531 $\pm$ 0.076 & 0.458 $\pm$ 0.125 & 0.467 $\pm$ 0.092 & 0.482 $\pm$ 0.064 & 0.451 $\pm$ 0.092 \\
\midrule
Age + Sex & Demo. & 0.608 $\pm$ 0.022 & 0.476 $\pm$ 0.016 & 0.609 $\pm$ 0.014 & 0.457 $\pm$ 0.028 & 0.470 $\pm$ 0.017 & 0.472 $\pm$ 0.014 & \textbf{0.637 $\pm$ 0.057} & \textbf{0.570 $\pm$ 0.030} \\
Signal QC (5 feat.) & Signal QC & 0.738 $\pm$ 0.046 & 0.677 $\pm$ 0.078 & 0.712 $\pm$ 0.049 & 0.700 $\pm$ 0.070 & 0.557 $\pm$ 0.069 & 0.547 $\pm$ 0.046 & 0.601 $\pm$ 0.101 & 0.554 $\pm$ 0.069 \\
Signal QC + Season & Signal QC & 0.782 $\pm$ 0.032 & 0.717 $\pm$ 0.089 & 0.775 $\pm$ 0.032 & 0.746 $\pm$ 0.072 & 0.536 $\pm$ 0.075 & 0.533 $\pm$ 0.052 & 0.548 $\pm$ 0.125 & 0.513 $\pm$ 0.066 \\
\bottomrule
\end{tabular}
\end{table*}

Table~\ref{tab:tdbrain_master} and Fig.~\ref{fig:cohorts_prov}(a) summarize eyes-closed results across all eight cohorts (Tables~S2--S3). Across all four case--control tasks, Riemannian geometry and foundation models reached high AUROCs, including in the age- and sex-matched MDD and ADHD cohorts (Age + Sex 0.476, 0.457): Riemann-FBTS led primary (0.923), matched (0.914), expanded (0.927), and ADHD vs. HC (0.905) splits, ahead of Riemann-TS (0.864) and REVE (0.843 LP, 0.835 FT). Among models without documented TDBRAIN overlap, LaBraM (0.791) and EEGPT (0.777) matched EEGNet (0.789) and exceeded Spectral LR (0.739). Late EC+EO fusion offered modest gains (+0.018 to +0.033 over the better single condition for foundation models, mixed vs. EO; Table~S3, Fig.~S1) and left Riemann-FBTS unchanged (0.923).

Within-clinic discrimination remained limited across all four tasks sharing clinical provenance (Table~\ref{tab:tdbrain_master}, right; Tables~S5 and S7C). Across 21 core EEG models, 15-fold eyes-closed AUROCs spanned 0.427--0.591: matched MDD vs. ADHD scored 0.458--0.562 (all LRT $p \ge 0.16$; representative repeat-averaged 95\% CIs spanning 0.50, e.g., Riemann-FBTS 0.517 [0.433, 0.600], LaBraM 0.527 [0.443, 0.608]; Table~S5), while matched MDD vs. other clinical conditions spanned 0.467--0.591 (pooled OOF 0.464--0.581; EEGPT 0.591, repeat-averaged 0.599 [0.539, 0.662], exploratory LRT $\chi^2=6.55$, $p=0.011$, non-significant after Holm correction; EO XGB 0.618). On rTMS ($N=167$), Age + Sex (0.637 response; 0.570 remission) exceeded every EEG model (top response: EEGPT 0.584, repeat-averaged 0.602 [0.514, 0.691], $p=0.081$; nominally significant LRTs had negative $\beta$, AUROC $<0.46$; Table~S5). Under strictly nested stacking (Table~S7C), Age + Sex + BDI-II reached $0.672\pm 0.061$ (pooled 0.665) for response and $0.703\pm 0.106$ (pooled 0.704) for remission; across six representative models (LaBraM-LP, EEGPT-LP, REVE-LP, EEGNet, Riemann-FBTS, Spectral LR), 15-fold mean CV changes did not exceed +0.002 ($-$0.025 to +0.002), and no pooled paired difference showed a statistically supported gain ($-$0.038 to +0.010; upper 95\% CI $\le +0.032$; unadjusted $p<0.05$ only for negative shifts). Substantial rTMS miscalibration occurred (ECE up to 0.37/0.41 vs. 0.04--0.17 MDD vs. HC; Fig.~S2a), with weak or negative baseline BDI-II correlations ($n=167$, $\rho \in [-0.23, +0.002]$; Fig.~S2b).

\subsection{Control-Cohort Provenance, Retraining, and Signal-Quality Sensitivity}
Control-cohort provenance stratification on primary MDD vs. HC revealed strong release-group sensitivity (Fig.~\ref{fig:cohorts_prov}(b), Table~S4). Nearly every EEG model separated MDD substantially better from the 128 release 3.1 controls than from the 47 original controls (e.g., Riemann-FBTS 0.971 vs. 0.792; REVE-FT 0.897 vs. 0.731; EEGNet 0.890 vs. 0.746; LaBraM 0.861 vs. 0.675; EEGPT 0.841 vs. 0.683; Spectral LR 0.776 vs. 0.646; matched-cohort exceptions with small gaps: LUNA $+0.003$, Spectral RF $+0.008$). Among healthy controls alone (original vs. release 3.1), MDD-trained scores strongly separated control groups after age/sex adjustment: Riemann-FBTS 0.805 ($\chi^2=73.7$, $p<10^{-16}$; residualized 0.863, $\chi^2=71.1$), REVE-FT 0.742 ($\chi^2=37.8$), EEGNet 0.738, LaBraM 0.725, and EEGPT 0.694. Independently, five non-spectral signal-quality scalars scored 0.738 on primary MDD vs. HC (0.782 with season), 0.677 matched, and 0.700 on ADHD vs. HC (0.746 with season), while falling to 0.513--0.601 within the clinic (Table~\ref{tab:tdbrain_master}).

Size-matched provenance-controlled retraining ($N=216$: 169 MDD + 47 original vs. three random 47-subject release 3.1 control subsamples; Section~S-I) directly demonstrated this sensitivity internally and externally (Fig.~\ref{fig:mechanism}(b), Table~S7A). Across all five representative models, replacing original with release 3.1 controls raised internal 19-ch CV AUROC (Riemann-FBTS $0.752 \to 0.911$, REVE-LP $0.707 \to 0.816$, LaBraM $0.684 \to 0.738$, EEGNet $0.637 \to 0.708$, Spectral LR $0.599 \to 0.698$) while lowering external AUROC under both the 3-subsample mean (e.g., REVE-LP $0.661 \to 0.450$, LaBraM $0.658 \to 0.566$) and the 3-subsample probability-averaged ensemble estimator used for paired bootstrap tests (Table~S7A): four of five drops survived Holm correction (REVE-LP $\Delta_{\text{Ens}}=+0.212$ [+0.132, +0.293], $p_{\text{Holm}}<0.002$; Riemann-FBTS $+0.155$, $p_{\text{Holm}}<0.002$; EEGNet $+0.145$, $p_{\text{Holm}}=0.002$; Spectral LR $+0.099$, $p_{\text{Holm}}=0.033$), whereas LaBraM showed a smaller, non-significant shift ($+0.075$ [$-$0.020, +0.171], $p_{\text{Holm}}=0.114$), inverting Malaysia from 0.651--0.865 (4/5 models) to 0.229--0.284 (except LaBraM 0.616).

\subsection{Cross-Site Generalization Across Three Countries}
\begin{figure*}[t]
\centering
\includegraphics[width=0.74\textwidth]{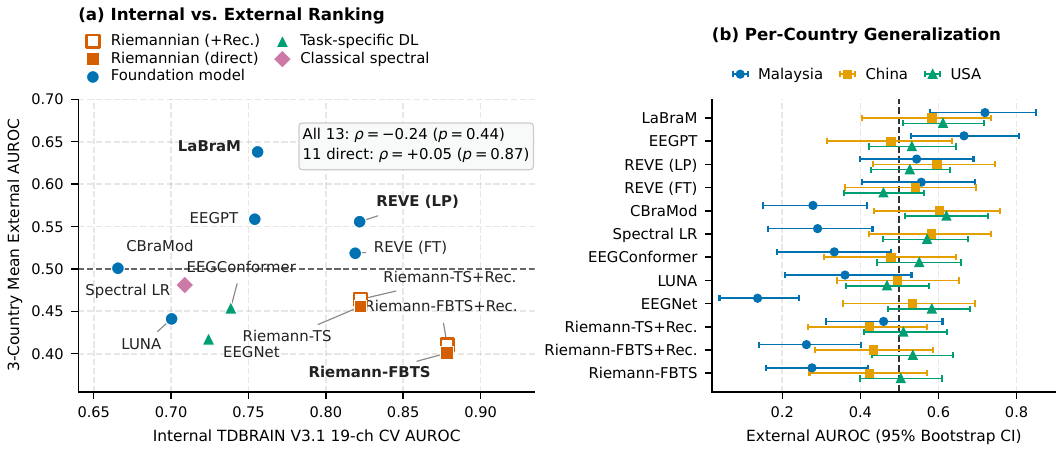}
\caption{Harmonized 19-channel cross-site transfer from TDBRAIN release 3.1 to Malaysia (Mumtaz, $N=58$), China (MODMA, $N=53$), and the United States (\texttt{ds003478}, $N=121$). (a) Internal TDBRAIN 19-ch CV AUROC vs. three-country mean external AUROC distinguishing 11 direct zero-shot configurations from 2 transductive unsupervised recentering baselines (+Rec., open squares). (b) Per-country ensemble AUROCs with 95\% subject-bootstrap confidence intervals; vertical dashed line marks chance (0.50).}
\label{fig:external}
\end{figure*}

\begin{table*}[t]
\centering
\caption{Cross-Site Transfer Performance (5-Fold Ensemble AUROC [95\% Bootstrap CI]) Sorted by Three-Country Mean}
\label{tab:external}
\setlength{\tabcolsep}{3.2pt}
\renewcommand{\arraystretch}{0.92}
\scriptsize
\begin{tabular}{@{}lllccccc@{}}
\toprule
Model & Family / Regime & Doc. Pretrain & TDBRAIN 19-ch CV & Malaysia (Mumtaz) & China (MODMA) & USA (\texttt{ds003478}) & 3-Country Mean \\
 & & Overlap* & ($N=344$) & ($N=58$) & ($N=53$) & ($N=121$) & ($\Delta$ vs. Internal) \\
\midrule
\textbf{LaBraM} & FM (direct ZS) & None doc. & 0.756 [0.698, 0.803] & \textbf{0.719 [0.579, 0.850]} & 0.583 [0.403, 0.734] & 0.612 [0.508, 0.716] & \textbf{0.638 ($-$0.118)} \\
EEGPT & FM (direct ZS) & Unknown & 0.754 [0.702, 0.805] & 0.665 [0.530, 0.805] & 0.478 [0.316, 0.635] & 0.532 [0.423, 0.644] & 0.559 ($-$0.195) \\
REVE (LP) & FM (frozen ZS) & TDBRAIN$^\dagger$ & 0.822 [0.778, 0.862] & 0.544 [0.400, 0.690] & 0.596 [0.433, 0.745] & 0.527 [0.427, 0.629] & 0.556 ($-$0.266) \\
REVE (FT) & FM (direct ZS) & TDBRAIN$^\dagger$ & 0.819 [0.771, 0.863] & 0.556 [0.405, 0.694] & 0.540 [0.362, 0.697] & 0.459 [0.359, 0.563] & 0.518 ($-$0.301) \\
CBraMod & FM (direct ZS) & None doc. & 0.666 [0.607, 0.719] & 0.279 [0.152, 0.418] & \textbf{0.603 [0.434, 0.758]} & \textbf{0.620 [0.515, 0.726]} & 0.501 ($-$0.165) \\
Spectral LR & Class. (direct ZS) & None & 0.709 [0.651, 0.760] & 0.290 [0.164, 0.431] & 0.582 [0.423, 0.734] & 0.571 [0.458, 0.676] & 0.481 ($-$0.228) \\
Riemann-TS+Rec. & Riem. (transd. DA) & None & 0.822 [0.778, 0.868] & 0.460 [0.313, 0.610] & 0.422 [0.265, 0.570] & 0.510 [0.410, 0.622] & 0.464 ($-$0.358) \\
Riemann-TS & Riem. (direct ZS) & None & 0.822 [0.778, 0.868] & 0.489 [0.338, 0.643] & 0.402 [0.249, 0.551] & 0.475 [0.371, 0.582] & 0.456 ($-$0.367) \\
EEGConformer & DL (direct ZS) & None & 0.739 [0.685, 0.790] & 0.333 [0.186, 0.477] & 0.478 [0.306, 0.644] & 0.551 [0.442, 0.657] & 0.454 ($-$0.284) \\
LUNA & FM (direct ZS) & None doc. & 0.700 [0.643, 0.750] & 0.361 [0.207, 0.531] & 0.494 [0.341, 0.652] & 0.468 [0.364, 0.575] & 0.441 ($-$0.259) \\
EEGNet & DL (direct ZS) & None & 0.724 [0.670, 0.773] & 0.137 [0.039, 0.243] & 0.533 [0.356, 0.694] & 0.583 [0.472, 0.682] & 0.418 ($-$0.307) \\
Riemann-FBTS+Rec. & Riem. (transd. DA) & None & \textbf{0.878 [0.844, 0.913]} & 0.262 [0.142, 0.401] & 0.434 [0.283, 0.585] & 0.534 [0.429, 0.636] & 0.410 ($-$0.468) \\
Riemann-FBTS & Riem. (direct ZS) & None & \textbf{0.878 [0.844, 0.913]} & 0.276 [0.159, 0.419] & 0.422 [0.270, 0.570] & 0.503 [0.399, 0.609] & 0.401 ($-$0.478) \\
\bottomrule
\multicolumn{8}{p{17.2cm}}{\scriptsize *Full Model $\times$ 4-Dataset Pretraining Exposure Matrix in Table~S1B. $^\dagger$REVE SSL pretraining included earlier TDBRAIN releases; Mumtaz appeared in REVE's supervised downstream evaluation \cite{elouahidi2025reve}.}
\end{tabular}
\end{table*}

Table~\ref{tab:external} and Fig.~\ref{fig:external} report harmonized 19-channel cross-site transfer (fold SDs and balanced accuracies in Table~S6). Internal TDBRAIN CV AUROC did not reliably predict three-country external generalization: unrounded Spearman $\rho=-0.24$ ($p=0.44$) across all 13 configurations and $\rho=+0.055$ ($p=0.87$) across the 11 direct zero-shot configurations (per-site across 13: $\rho=-0.63$, $p=0.022$ on MODMA; $\rho=-0.44$, $p=0.14$ on \texttt{ds003478}).

At the model level, internal leader Riemann-FBTS (0.878) finished last externally (0.401, $-$0.478; Malaysia 0.276), and transductive recentering yielded non-significant gains ($\Delta=+0.009$ [$-$0.011, +0.031], $p=0.352$; Riemann-TS +0.008). Scratch deep models and Spectral LR also inverted on Malaysia (0.137--0.333) while staying 0.478--0.583 on China and USA. Conversely, LaBraM (seventh internally, 0.756; no documented overlap \cite{jiang2024labram}) led externally across all three sites (mean 0.638: Malaysia 0.719, bAcc 0.644; USA 0.612, bAcc 0.509; China 0.583, CI spanning 0.50). Under Holm-adjusted paired three-site bootstrap tests (Table~S7D), LaBraM significantly outperformed Riemann-FBTS ($\Delta=+0.237$ [+0.138, +0.333], $p_{\text{Holm}}<0.003$), Riemann-FBTS+Rec. (+0.228), EEGNet (+0.220), and Spectral LR (+0.157, $p_{\text{Holm}}=0.008$), and was numerically higher than EEGPT (+0.079, unadjusted $p=0.033$, $p_{\text{Holm}}=0.133$) and REVE-LP (+0.082 [$-$0.0003, +0.1677], $p=0.052$, $p_{\text{Holm}}=0.155$, non-significant). Frozen REVE-LP (0.556) exceeded REVE-FT (0.518) non-significantly ($p=0.195$); CBraMod achieved the highest point estimates on China (0.603) and USA (0.620) yet inverted on Malaysia (0.279).

\subsection{Spectral, Amplitude, and Provenance Associations With Cross-Site Divergence}
\begin{figure*}[t]
\centering
\includegraphics[width=0.76\textwidth]{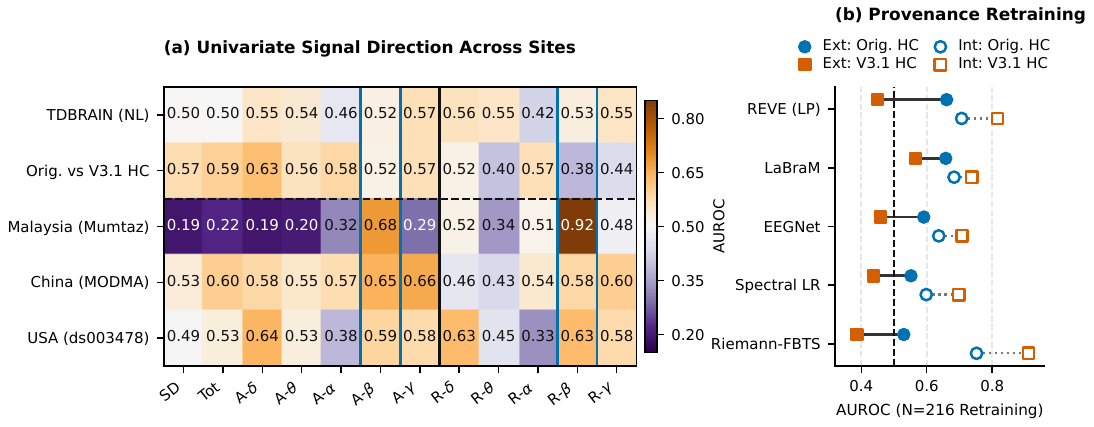}
\caption{(a) Exploratory univariate AUROC ($>0.50$: MDD $>$ HC in NL/MY/CN, BDI $\ge 13$ $>$ $\le 7$ in USA, or original $>$ release 3.1 HC) for median channel SD, total power (Tot), and absolute (A) and relative (R) band powers; blue boxes mark beta power. (b) Size-matched provenance retraining ($N=216$: 169 MDD + 47 original vs. 47 release 3.1 HC, 3-subsample mean) contrasting 3-country external mean (filled) and internal 19-ch CV AUROC (open).}
\label{fig:mechanism}
\end{figure*}

Exploratory univariate AUROCs across the four 19-channel cohorts (Fig.~\ref{fig:mechanism}(a)) showed higher broadband amplitude and absolute low-frequency power in TDBRAIN original vs. release 3.1 controls (SD 0.573, total power 0.595, absolute $\delta$ 0.627), opposite to Malaysia where MDD showed sharply lower amplitude (SD 0.192, total power 0.217, absolute $\delta$ 0.193). Beta power showed positive univariate direction across all four sites, though minimal on TDBRAIN (absolute $\beta$ 0.521--0.679; relative $\beta$ 0.526 NL, 0.923 MY, 0.583 CN, 0.632 US).

Exploratory Fold-0 gain perturbations and trace-normalization checks separated global gain sensitivity from broader cohort-dependent shifts (Tables~S7B1--S7B2). Under asymmetric scaling ($a_{\text{MDD}}=0.5, a_{\text{HC}}=1.0$), scale-sensitive classifiers degraded (Spectral LR $0.747 \to 0.513$, EEGNet $0.769 \to 0.683$, Riemann-FBTS $0.902 \to 0.831$, LaBraM $0.755 \to 0.722$), while per-window standardized REVE (0.841 FT, 0.873 LP) and trace-normalized Riemann-FBTS (0.906) showed unchanged AUROC under the tested perturbations. Yet externally, trace-normalized Riemann-FBTS ($\tilde{C}=C/\text{tr}(C)$) still inverted on Malaysia (0.196; mean 0.365; 0.375 with recentering; Riemann-TS 0.383/0.388). Alongside provenance retraining, where per-window standardized REVE-LP also inverted on Malaysia under release 3.1 controls, cross-site failures thus involve broader cohort-dependent signal differences beyond global gain scaling, compounded by gain sensitivity in unnormalized models.

\section{Discussion}
\subsection{Interpreting Case--Control Versus Within-Clinic Discrepancy}
Our principal finding is a marked discrepancy between single-center case--control accuracy and within-clinic clinical discrimination. On TDBRAIN release 3.1, Riemannian covariance pipelines and pretrained EEG foundation models attained high AUROCs separating MDD or ADHD from healthy controls even after strict 1:1 age and sex matching. Three converging observations indicate that case--control performance on multi-release archives reflects substantial cohort-composition and control-cohort provenance contributions rather than disorder-specific neurophysiology alone: (i) MDD-trained classifiers separated original from release 3.1 healthy controls alone at AUROCs up to 0.863 after demographic adjustment; (ii) five EEG-derived non-spectral signal-quality scalars reached 0.738 on primary MDD vs. HC (0.782 with season) yet dropped toward chance within the clinic; and (iii) across two age- and sex-matched differential diagnostic tasks and two rTMS prognostic tasks sharing clinical provenance, all 21 core EEG models remained near chance, nested stacking across six representative models did not yield statistically supported gains beyond clinical covariates (\texttt{Age+Sex+BDI\_pre}), and MDD probabilities showed weak or negative correlations with baseline BDI-II severity.

These findings parallel shortcut learning in medical imaging \cite{degrave2021ai,geirhos2020shortcut,varoquaux2022machine} and clinical EEG observations in ADformer \cite{wang2025adformer}, where separating distinct disorders proved far harder than separating patients from controls. Our limited rTMS prognostic performance also concurs with independent non-replication studies \cite{krepel2018nonreplication} and meta-analyses \cite{widge2019eeg}. Weak within-clinic performance may also reflect genuine clinical and statistical factors beyond provenance shortcuts: diagnostic overlap across comorbid syndromes, heterogeneous medication histories and rTMS protocols, moderate within-clinic sample sizes ($N=167\text{--}302$), and low signal-to-noise ratio of single-session 2-min resting EEG. Nevertheless, the substantial probability miscalibration observed on rTMS tasks (ECE up to 0.37--0.41) highlights the need for calibration assessment before deployment under weak prognostic signal regimes.

\subsection{Cross-Site Ranking Instability and Representation Robustness}
Internal cross-validation on a single archive did not reliably predict external generalization across held-out external datasets. Filter-bank Riemannian geometry led every internal TDBRAIN split yet finished last externally, and neither transductive Karcher recentering \cite{rodrigues2019rpa} nor trace normalization produced a statistically supported improvement (recentering yielded a small numerical gain, +0.009). Removing global amplitude scale or aligning site-level covariance means may be insufficient when classifiers are sensitive to cohort-dependent covariance structure. The size-matched provenance-controlled retraining experiment provided further evidence of sensitivity to control-cohort composition, with internal CV AUROC rising and external AUROC falling across all five representative classifiers (statistically significantly for four of five after Holm correction, with LaBraM showing the smallest shift).

Among evaluated models, LaBraM (with no documented overlap across the four sites) achieved the strongest multi-country transfer \cite{jiang2024labram}, outperforming Riemannian, task-specific deep, and classical baselines in paired bootstrap testing. One plausible hypothesis is that LaBraM's vector-quantized tokenizer, which reconstructs local Fourier amplitude and phase spectra, attenuates sensitivity to raw acquisition variance and better preserves cross-site spectral patterns, complementing spectral-equalization findings in FetalSleepNet \cite{tang2026fetalsleepnet}. However, two caveats temper this interpretation: first, LaBraM's external discrimination remained modest (mean 0.638, China 95\% CI spanning 0.50, and USA balanced accuracy 0.509 at a fixed 0.5 threshold, underscoring the gap between rank discrimination and calibrated clinical utility); second, although relative beta power was elevated across sites, beta power can reflect non-specific physiological, electromyographic, vigilance, medication, or acquisition factors rather than a confirmed depression biomarker \cite{newson2019review}. Similarly, the numerical advantage of frozen REVE linear probing over full fine-tuning ($p=0.195$) aligns conceptually with representation preservation in SingLEM \cite{sukhbaatar2025singlem} but did not reach statistical significance here and merits testing on larger multi-center cohorts alongside state-space and topology-agnostic encoders \cite{wang2025eegmamba,doner2025luna}.

Taken together, these observations carry concrete implications for algorithm development and clinical validation. Rather than treating single-site case--control AUROC as a biomarker proxy, future EEG foundation-model studies should examine how pretraining objectives interact with cohort composition, montage heterogeneity, and label granularity. Our results support a four-part evaluation framework: (i) map documented pretraining exposure transparently across source and target sites; (ii) pair case--control splits with control-provenance stratification and EEG-derived non-spectral signal-quality baselines; (iii) prioritize within-clinic differential diagnosis, nested clinical-covariate stacking, and calibration checks; and (iv) report direct zero-shot cross-site transfer separately from transductive adaptation.

\subsection{Limitations}
Several limitations should be considered. First, we analyzed brief 2-min resting-state recordings; task-evoked paradigms or longitudinal multi-session EEG may encode diagnostic or prognostic information absent at rest. Second, external testing was restricted to depression-related case--control classification across moderate per-site samples ($N=53\text{--}121$, yielding wide CIs especially on China MODMA, $N=53$) and did not independently evaluate differential diagnosis or rTMS prognosis. Third, \texttt{ds003478} defines cohorts among college-age adults via BDI thresholds in \texttt{participants.tsv} ($\ge 13$ vs. $\le 7$) rather than structured DSM clinical interviews. Fourth, size-matched provenance retraining cannot fully isolate acquisition differences from demographic or other cohort-composition differences, and trace-normalization and retraining analyses performed on the same external datasets represent exploratory sensitivity analyses rather than validation on new independent cohorts. Fifth, direct zero-shot transfer excluded few-shot target calibration, documented pretraining exposure mapping relies on published disclosures (including REVE's supervised downstream evaluation on Mumtaz), and retrospective clinical heterogeneity in TDBRAIN (medications, comorbidities, and three rTMS protocols) may attenuate within-clinic discrimination.

\section{Conclusion}
Across 968 participants from four countries and 21 core EEG classifiers, strong single-center psychiatric case--control accuracy in resting-state EEG did not ensure within-clinic specificity, statistically supported incremental rTMS prognostic utility, or reliable cross-site transfer. On TDBRAIN release 3.1, high case--control AUROCs coincided with pronounced control-cohort provenance and signal-quality sensitivity, while all models remained near chance on within-clinic differential and prognostic tasks. Across three held-out external datasets, internal rankings did not reliably predict external performance, and provenance-controlled retraining confirmed sensitivity to control-cohort selection. Incorporating provenance checks, within-clinic endpoints, and multi-site zero-shot validation can strengthen the validity of clinical EEG evaluation.

\section*{Data, Code, and Ethics Availability}
All datasets are publicly accessible de-identified archives under dataset-specific registration or data-use terms: TDBRAIN release 3.1 (DOI: 10.1038/s41597-022-01409-z), Mumtaz (10.6084/m9.figshare.4244171.v2; 10.1371/journal.pone.0171409), MODMA (10.1038/s41597-022-01211-x), and OpenNeuro \texttt{ds003478} (10.18112/openneuro.ds003478.v1.1.0; 10.1162/cpsy\_a\_00024). Original studies obtained ethics approval and informed consent. The analysis codebase will be made publicly available upon acceptance in a peer-reviewed journal. The authors declare no conflicts of interest.

\section*{Acknowledgment}
The authors thank the Brainclinics Foundation, Hospital Universiti Sains Malaysia, Lanzhou University, and OpenNeuro \texttt{ds003478} contributors for open EEG archives, and all participants.

\renewcommand{\IEEEbibitemsep}{0pt}
\bibliographystyle{IEEEtran}
\bibliography{references}

\clearpage
\renewcommand{\topfraction}{0.95}
\renewcommand{\bottomfraction}{0.90}
\renewcommand{\textfraction}{0.05}
\renewcommand{\floatpagefraction}{0.85}
\renewcommand{\dbltopfraction}{0.95}
\renewcommand{\dblfloatpagefraction}{0.85}
\setcounter{section}{0}
\setcounter{subsection}{0}
\setcounter{table}{0}
\setcounter{figure}{0}
\renewcommand{\thesection}{S-\Roman{section}}
\renewcommand{\thetable}{S\arabic{table}}
\renewcommand{\thefigure}{S\arabic{figure}}
\renewcommand{\theHsection}{S\arabic{section}}
\renewcommand{\theHsubsection}{S\arabic{section}.\arabic{subsection}}
\renewcommand{\theHtable}{S\arabic{table}}
\renewcommand{\theHfigure}{S\arabic{figure}}
\twocolumn[
  \begin{center}
    {\LARGE\bfseries Supplementary Material: Evaluating Resting-State EEG Foundation Models for Psychiatric Classification\par}
    \vspace{0.6em}
    {\large Jasmeet~Singh~Bindra and Siddharth~Panwar\par}
    \vspace{1.2em}
  \end{center}
]

\section{Extended Methods, Data Integrity, and Provenance}
\subsection{Software Environment, Cohorts, and Data-Integrity Checks}
All preprocessing, training, and evaluation ran in Python 3.12.15 with PyTorch 2.14.1+cu126, Braindecode 1.8.1, MNE-Python 1.13.2, scikit-learn 1.9.1, SciPy 1.18.1, NumPy 2.5.4, and pandas 3.1.0. For TDBRAIN release 3.1, each participant contributed one recording session (their earliest session with both 2-min EC and EO BDF files). Formal MDD ($n=169$, age $45.3\pm 13.8$ yr, 50.3\% male) required \texttt{formal\_status = MDD}; expanded MDD ($n=347$) additionally included \texttt{formal\_status = UNKNOWN} with \texttt{MDD} in \texttt{indication} while excluding \texttt{BIPOLAR} comorbidity. Healthy controls ($n=175$) comprised 47 earlier-release controls (\texttt{sub-87974617} onward: age $30.4\pm 12.8$ yr, 34.0\% male) and 128 release 3.1 controls (\texttt{sub-87958013}--\texttt{sub-87971381}: age $44.0\pm 17.3$ yr, 43.8\% male). All matched cohorts used optimal 1:1 Hungarian assignment (\texttt{scipy.optimize.linear\_sum\_assignment}) within exact \texttt{sex\_code} strata ($\pm 2.0$-yr age caliper, deterministic tie-breaking $\sim\mathcal{U}[0,10^{-6}]$, seed 0). For rTMS ($N=167$ formal MDD across three protocols: protocol 1 $n=44$, protocol 2 $n=87$, protocol 3 $n=32$, unspecified $n=4$), response was $\ge 50\%$ Beck Depression Inventory-II (BDI-II) reduction (minimum responder 50.0\%, maximum non-responder 48.6\%) and remission was post-treatment BDI-II $\le 13$.

External datasets underwent two explicit integrity checks: (i) on Malaysia Mumtaz ($N=58$ of 64 with complete EC EDFs: 30 DSM-IV MDD, 28 HC), subject aggregation used full cohort-qualified file stems (\texttt{MDD\_S*\_EC} vs. \texttt{H\_S*\_EC}; 58 unique IDs, preventing any cross-group ID collision); (ii) on USA OpenNeuro \texttt{ds003478} ($N=121$ of 122 college-age participants, age $18.9\pm 1.2$ yr), binary labels used the \texttt{BDI} score in \texttt{participants.tsv} ($\ge 13$ vs. $\le 7$), excluding only \texttt{sub-038} (missing \texttt{BDI} and demographics), and extracted EC segments strictly from the first resting-state session (\texttt{task-Rest\_run-01\_eeg.set}). On China MODMA ($N=53$: 24 MDD, 29 HC), 128-channel HydroCel recordings were mapped to 19 10--20 electrodes via E22, E9, E33, E24, E11, E124, E122, E45, E36, Cz, E104, E108, E58, E52, E62, E92, E96, E70, and E83.

\subsection{Signal Processing, Model Training, and Window Balance}
Bad channels were flagged on an EOG-corrected probe copy if robust IQR SD $<0.5$ $\mu$V, SD ratio fell outside $[0.2, 4.0]$ relative to the channel median, or median 2-s max $|r| < 0.30$, then spherically spline-interpolated. Welch PSD features used 2-s Hann segments (50\% overlap) averaged over kept 4-s windows, yielding 265 features on 26 channels (195 on 19 channels): $\log_{10}$ absolute and relative power across five bands ($\delta$: 1--4, $\theta$: 4--8, $\alpha$: 8--13, $\beta$: 13--30, $\gamma$: 30--45 Hz), frontal alpha asymmetries (F4--F3, F8--F7), theta/beta ratios (Fz, Cz), and posterior individual alpha peak frequency (7--13 Hz). Deep models resampled windows via \texttt{resample\_poly}; BIOT used 18 bipolar derivations (C3/C4 average-referenced for the final two channels) and BENDR used 19 10--20 channels plus \texttt{SCALE}.

Neural models trained with batch size 64, AdamW, 10\% linear warmup + cosine decay, inverse-frequency class weights, gradient clipping (1.0), bf16 autocast, and subject-disjoint 15\% inner-validation early stopping on subject-level AUROC (seeds $2026 + 100\cdot\text{repeat} + \text{fold}$). Scratch networks used lr $10^{-3}$ (EEGConformer $2\times 10^{-4}$), weight decay $10^{-2}$, 60 epochs, patience 12; foundation models used backbone lr $5\times 10^{-5}$, head lr $10^{-3}$, weight decay $5\times 10^{-2}$, 30 epochs, patience 8. On primary TDBRAIN ($N=344$), accepted window counts were relatively uniform across participants (min 34, median 57, IQR 56--57, max 57), limiting variation in per-subject optimization weight alongside equal-weight subject probability averaging. Balanced accuracy used threshold 0.50; pooled out-of-fold scores in Table~S5 pool predictions across all 15 folds, whereas subject-level bootstrap CIs average each participant's probabilities across the three CV repeats.

\subsection{Protocols for Targeted Validation Experiments}
\textit{(1) Provenance-controlled retraining:} Five representative 19-ch classifiers were trained under 5-fold stratified CV (seed 2026) on identically sized cohorts ($N=216$: 169 MDD + 47 original controls vs. 169 MDD + three random 47-subject release 3.1 control subsamples drawn with seed 42; subsample mean ages 47.0, 45.5, and 44.6 yr; 38.3--42.6\% male) and ensembled onto the three external sites. Table~S7A explicitly separates the two V3.1 summary estimators: the mean of the three per-subsample AUROCs ($\frac{1}{3}\sum_s \text{AUC}(y,p_s)$) and the AUROC of the probability-averaged three-subsample ensemble ($\text{AUC}(y,\frac{1}{3}\sum_s p_s)$), on which paired $\Delta_{\text{Ens}}$ is evaluated. \textit{(2) Trace normalization and gain perturbation:} For trace-normalized Riemannian models, each 4-s window Ledoit--Wolf covariance was normalized as $\tilde{C}_w = C_w / \text{tr}(C_w)$ before subject-level SPD Karcher averaging. Exploratory gain perturbations multiplied cleaned 250 Hz Fold-0 test windows by $a \in \{0.5, 0.75, 1.0, 1.5, 2.0\}$ (uniform) or $a_{\text{MDD}}=0.5, a_{\text{HC}}=1.0$ (asymmetric) prior to bandpower, covariance, or model resampling. \textit{(3) Strictly nested rTMS clinical + EEG stacking:} Within each of 15 outer CV splits, training-fold EEG logits ($\text{clip}(p, 10^{-4}, 1-10^{-4})$) were generated strictly by inner cross-fitting within the outer training partition (4-fold inner CV for Spectral LR, Riemann-FBTS, and zero-BatchNorm frozen foundation-model representations LaBraM-LP, EEGPT-LP, and REVE-LP; 3-fold inner CV for scratch EEGNet) with zero access to outer-test subjects; outer-test logits were produced by refitting the EEG model on the full outer training partition, and a standardized L2 logistic regression ($C=1.0$) combined \texttt{age}, \texttt{sex}, \texttt{bdi\_pre}, and the EEG logit. Fixed $C=1.0$ yielded Age + Sex response AUROC 0.638 vs. 0.637 for nested-tuned L2 LR in Table~II. \textit{(4) Paired bootstrap inference and multiplicity:} All external and stacking $\Delta\text{AUROC}$ 95\% CIs and two-sided $p$-values ($p = 2\min(\Pr(\Delta^*\le 0), \Pr(\Delta^*\ge 0))$, minimum nonzero resolution $2/B = 0.0004$) used $B=5{,}000$ class-stratified subject bootstrap resamples (averaged across sites for three-country contrasts), conditional on the fitted models and observed cohorts, with Holm--Bonferroni adjusted $p$-values ($p_{\text{Holm}}$) reported across planned comparison families.

\begin{table}[!ht]
\addtocounter{table}{-1}
\renewcommand{\thetable}{S1B}
\centering
\caption{Model $\times$ Four-Dataset Pretraining Exposure Matrix (SSL)}
\label{tab:s1b}
\setlength{\tabcolsep}{3.0pt}
\renewcommand{\arraystretch}{0.95}
\scriptsize
\begin{tabular}{@{}lcccc@{}}
\toprule
Foundation Model & TDBRAIN & Mumtaz & MODMA & \texttt{ds003478} \\
\midrule
LaBraM & No doc. & No doc. & No doc. & No doc. \\
CBraMod (TUEG only) & No doc. & No doc. & No doc. & No doc. \\
LUNA (TUEG + Siena) & No doc. & No doc. & No doc. & No doc. \\
BIOT (6 datasets) & No doc. & No doc. & No doc. & No doc. \\
BENDR (TUEG only) & No doc. & No doc. & No doc. & No doc. \\
EEGPT (mixed corpus) & Unknown & Unknown & Unknown & Unknown \\
REVE-base (92 datasets) & Confirmed* & No SSL$^\dagger$ & No doc. & No doc. \\
\bottomrule
\multicolumn{5}{p{8.2cm}}{\scriptsize *Earlier TDBRAIN releases included in REVE SSL pretraining; all checkpoints are official SSL backbones (not task-fine-tuned). $^\dagger$Mumtaz appeared in REVE's supervised downstream evaluation, distinct from SSL pretraining.}
\end{tabular}
\end{table}
\renewcommand{\thetable}{S\arabic{table}}

\begin{table*}[!t]
\centering
\caption{Model Specifications, Input Conventions, Official Pretrained Backbone Checkpoints, and Weight-Loading Verification}
\label{tab:s1}
\setlength{\tabcolsep}{3.0pt}
\renewcommand{\arraystretch}{0.95}
\scriptsize
\begin{tabular}{@{}lllccccp{4.55cm}@{}}
\toprule
Model & Family & Params & $f_s$ (Hz) & Montage & Input Scaling & Loaded Weights* & Official Pretrained Checkpoint (HuggingFace) \\
\midrule
EEGNet & Task DL & 3,002 & 250 & 26 / 19 ch & Fold ch-zscore & Scratch & None \\
TSception & Task DL & 403,115 & 250 & 26 ch & Fold ch-zscore & Scratch & None \\
EEGConformer & Task DL & 795,906 & 250 & 26 / 19 ch & Fold ch-zscore & Scratch & None \\
Medformer & Task DL & 2,171,522 & 250 & 26 ch & Fold ch-zscore & Scratch & None \\
\midrule
BIOT & FM & 3,187,202 & 200 & 18 bipolar & 95th-pct norm & 99.98\% (56/58) & \texttt{braindecode/biot-pretrained-}\\
 & & & & & & & \texttt{six-datasets-18chs} \\
CBraMod & FM & 4,965,602 & 200 & 26 / 19 ch & $\mu\text{V}/100$ & 99.16\% (211/213) & \texttt{braindecode/cbramod-pretrained} \\
LaBraM & FM & 5,818,138 & 200 & 26 / 19 ch & $\mu\text{V}/100$ & 99.99\% (221/223) & \texttt{braindecode/labram-pretrained} \\
LUNA-base & FM & 7,101,499 & 256 & 26 / 19 ch & Per-win zscore & 92.56\% (199/208)$^\dagger$ & \texttt{PulpBio/LUNA} (\texttt{LUNA\_base.safetensors}) \\
EEGPT & FM & 25,320,946 & 256 & 26 / 19 ch & $\mu\text{V}/1000$ & 99.87\% (102/107) & \texttt{braindecode/eegpt-pretrained} \\
REVE-base & FM & 69,402,114 & 200 & 26 / 19 ch & Per-win zscore ($\pm 15$) & 99.69\% (139/143) & \texttt{brain-bzh/reve-base} \\
BENDR (enc.) & FM & 157,146,683 & 256 & 19 ch+SCALE & Win min--max & 99.996\% (99/102) & \texttt{braindecode/braindecode-bendr} \\
\bottomrule
\multicolumn{8}{p{17.2cm}}{\scriptsize *Percentage of total model parameters loaded from the pretrained checkpoint; parentheses report (loaded / total model tensors). For all seven FMs, 100\% of pretrained encoder weights loaded with zero shape mismatches; remaining parameters belong exclusively to newly initialized classification heads. $^\dagger$For LUNA-base, all 199/199 pretrained encoder tensors loaded; the 9 unloaded tensors (7.44\% of parameters) comprise the newly initialized downstream attention-aggregation classification head (\texttt{final\_layer.learned\_agg}, \texttt{decoder\_attn}, \texttt{decoder\_ffn}).}
\end{tabular}
\end{table*}

\begin{table*}[!p]
\centering
\caption{Complete 29-Configuration Eyes-Closed AUROC (Mean $\pm$ SD Across 15 Folds) on All Eight TDBRAIN Release 3.1 Cohorts}
\label{tab:s2}
\setlength{\tabcolsep}{2.7pt}
\renewcommand{\arraystretch}{0.94}
\scriptsize
\begin{tabular}{@{}lcccc|cccc@{}}
\toprule
Model & MDD vs. HC & MDD Mat. & MDD Exp. & ADHD vs. HC & MDD vs. ADHD & MDD vs. Other & rTMS Resp. & rTMS Remit. \\
\midrule
Riemann-FBTS & 0.923 $\pm$ 0.024 & 0.914 $\pm$ 0.040 & 0.927 $\pm$ 0.029 & 0.905 $\pm$ 0.040 & 0.541 $\pm$ 0.082 & 0.512 $\pm$ 0.068 & 0.476 $\pm$ 0.080 & 0.485 $\pm$ 0.096 \\
Riemann-FBTS (deconf) & 0.912 $\pm$ 0.026 & 0.912 $\pm$ 0.040 & 0.915 $\pm$ 0.037 & 0.906 $\pm$ 0.047 & 0.552 $\pm$ 0.080 & 0.513 $\pm$ 0.063 & 0.488 $\pm$ 0.071 & 0.480 $\pm$ 0.095 \\
Riemann-TS & 0.864 $\pm$ 0.028 & 0.856 $\pm$ 0.049 & 0.865 $\pm$ 0.038 & 0.845 $\pm$ 0.064 & 0.553 $\pm$ 0.081 & 0.479 $\pm$ 0.056 & 0.454 $\pm$ 0.095 & 0.469 $\pm$ 0.097 \\
Riemann-TS (deconf) & 0.855 $\pm$ 0.025 & 0.858 $\pm$ 0.044 & 0.857 $\pm$ 0.037 & 0.847 $\pm$ 0.062 & 0.562 $\pm$ 0.082 & 0.484 $\pm$ 0.055 & 0.487 $\pm$ 0.110 & 0.490 $\pm$ 0.084 \\
REVE (LP)* & 0.843 $\pm$ 0.049 & 0.803 $\pm$ 0.053 & --- & --- & --- & --- & --- & --- \\
REVE (FT) & 0.835 $\pm$ 0.052 & 0.807 $\pm$ 0.046 & 0.852 $\pm$ 0.031 & 0.813 $\pm$ 0.041 & 0.473 $\pm$ 0.072 & 0.510 $\pm$ 0.061 & 0.487 $\pm$ 0.073 & 0.433 $\pm$ 0.107 \\
LaBraM & 0.791 $\pm$ 0.055 & 0.752 $\pm$ 0.071 & 0.835 $\pm$ 0.035 & 0.723 $\pm$ 0.065 & 0.538 $\pm$ 0.101 & 0.544 $\pm$ 0.068 & 0.504 $\pm$ 0.055 & 0.470 $\pm$ 0.079 \\
EEGNet & 0.789 $\pm$ 0.060 & 0.676 $\pm$ 0.118 & 0.847 $\pm$ 0.043 & 0.720 $\pm$ 0.084 & 0.534 $\pm$ 0.084 & 0.537 $\pm$ 0.071 & 0.476 $\pm$ 0.088 & 0.476 $\pm$ 0.118 \\
EEGPT & 0.777 $\pm$ 0.043 & 0.748 $\pm$ 0.064 & 0.797 $\pm$ 0.040 & 0.738 $\pm$ 0.079 & 0.516 $\pm$ 0.099 & 0.591 $\pm$ 0.085 & 0.584 $\pm$ 0.078 & 0.448 $\pm$ 0.089 \\
EEGPT (LP)* & 0.773 $\pm$ 0.058 & 0.720 $\pm$ 0.072 & --- & --- & --- & --- & --- & --- \\
EEGConformer & 0.761 $\pm$ 0.050 & 0.693 $\pm$ 0.080 & 0.793 $\pm$ 0.058 & 0.659 $\pm$ 0.075 & 0.467 $\pm$ 0.086 & 0.548 $\pm$ 0.085 & 0.490 $\pm$ 0.078 & 0.497 $\pm$ 0.090 \\
CBraMod (LP)* & 0.759 $\pm$ 0.049 & 0.683 $\pm$ 0.089 & --- & --- & --- & --- & --- & --- \\
TSception & 0.751 $\pm$ 0.058 & 0.704 $\pm$ 0.065 & 0.772 $\pm$ 0.038 & 0.650 $\pm$ 0.058 & 0.550 $\pm$ 0.071 & 0.548 $\pm$ 0.077 & 0.439 $\pm$ 0.106 & 0.473 $\pm$ 0.092 \\
LUNA & 0.749 $\pm$ 0.055 & 0.688 $\pm$ 0.063 & 0.788 $\pm$ 0.047 & 0.686 $\pm$ 0.060 & 0.516 $\pm$ 0.091 & 0.553 $\pm$ 0.047 & 0.479 $\pm$ 0.073 & 0.471 $\pm$ 0.084 \\
Spectral LR & 0.739 $\pm$ 0.046 & 0.703 $\pm$ 0.070 & 0.746 $\pm$ 0.049 & 0.586 $\pm$ 0.065 & 0.506 $\pm$ 0.076 & 0.547 $\pm$ 0.062 & 0.427 $\pm$ 0.092 & 0.435 $\pm$ 0.080 \\
CBraMod & 0.736 $\pm$ 0.054 & 0.640 $\pm$ 0.060 & 0.758 $\pm$ 0.040 & 0.631 $\pm$ 0.072 & 0.536 $\pm$ 0.081 & 0.522 $\pm$ 0.065 & 0.435 $\pm$ 0.065 & 0.452 $\pm$ 0.090 \\
Spectral LR (deconf) & 0.734 $\pm$ 0.046 & 0.704 $\pm$ 0.070 & 0.742 $\pm$ 0.043 & 0.600 $\pm$ 0.076 & 0.517 $\pm$ 0.081 & 0.559 $\pm$ 0.063 & 0.523 $\pm$ 0.117 & 0.494 $\pm$ 0.085 \\
LaBraM (LP)* & 0.731 $\pm$ 0.064 & 0.656 $\pm$ 0.129 & --- & --- & --- & --- & --- & --- \\
BENDR & 0.723 $\pm$ 0.070 & 0.707 $\pm$ 0.089 & 0.778 $\pm$ 0.059 & 0.678 $\pm$ 0.070 & 0.488 $\pm$ 0.088 & 0.499 $\pm$ 0.071 & 0.548 $\pm$ 0.070 & 0.468 $\pm$ 0.129 \\
Spectral XGB (deconf) & 0.706 $\pm$ 0.061 & 0.631 $\pm$ 0.084 & 0.731 $\pm$ 0.046 & 0.519 $\pm$ 0.064 & 0.506 $\pm$ 0.037 & 0.537 $\pm$ 0.071 & 0.530 $\pm$ 0.076 & 0.527 $\pm$ 0.095 \\
BIOT & 0.689 $\pm$ 0.043 & 0.649 $\pm$ 0.098 & 0.713 $\pm$ 0.043 & 0.531 $\pm$ 0.076 & 0.458 $\pm$ 0.125 & 0.467 $\pm$ 0.092 & 0.482 $\pm$ 0.064 & 0.451 $\pm$ 0.092 \\
BIOT (LP)* & 0.687 $\pm$ 0.049 & 0.634 $\pm$ 0.105 & --- & --- & --- & --- & --- & --- \\
Medformer & 0.687 $\pm$ 0.057 & 0.660 $\pm$ 0.069 & 0.729 $\pm$ 0.055 & 0.651 $\pm$ 0.091 & 0.504 $\pm$ 0.080 & 0.538 $\pm$ 0.070 & 0.481 $\pm$ 0.104 & 0.500 $\pm$ 0.106 \\
LUNA (LP)* & 0.679 $\pm$ 0.079 & 0.577 $\pm$ 0.075 & --- & --- & --- & --- & --- & --- \\
Spectral RF & 0.676 $\pm$ 0.055 & 0.653 $\pm$ 0.069 & 0.701 $\pm$ 0.067 & 0.577 $\pm$ 0.095 & 0.507 $\pm$ 0.070 & 0.567 $\pm$ 0.064 & 0.471 $\pm$ 0.082 & 0.495 $\pm$ 0.085 \\
Spectral RF (deconf) & 0.676 $\pm$ 0.063 & 0.637 $\pm$ 0.077 & 0.707 $\pm$ 0.054 & 0.572 $\pm$ 0.096 & 0.527 $\pm$ 0.057 & 0.566 $\pm$ 0.067 & 0.526 $\pm$ 0.083 & 0.528 $\pm$ 0.102 \\
Spectral XGB & 0.676 $\pm$ 0.045 & 0.646 $\pm$ 0.069 & 0.718 $\pm$ 0.041 & 0.546 $\pm$ 0.072 & 0.489 $\pm$ 0.058 & 0.559 $\pm$ 0.056 & 0.439 $\pm$ 0.111 & 0.478 $\pm$ 0.064 \\
Age + Sex & 0.608 $\pm$ 0.022 & 0.476 $\pm$ 0.016 & 0.609 $\pm$ 0.014 & 0.457 $\pm$ 0.028 & 0.470 $\pm$ 0.017 & 0.472 $\pm$ 0.014 & 0.637 $\pm$ 0.057 & 0.570 $\pm$ 0.030 \\
BENDR (LP)* & 0.538 $\pm$ 0.071 & 0.522 $\pm$ 0.073 & --- & --- & --- & --- & --- & --- \\
\bottomrule
\multicolumn{9}{l}{\scriptsize *Frozen linear-probing (LP) variants (7) were evaluated specifically on primary and matched MDD vs. HC; dashes (---) denote cohorts not run under LP.}
\end{tabular}
\end{table*}

\section{Eyes-Closed, Eyes-Open, and Late-Fusion Comparisons}
\begin{figure*}[!p]
\centering
\includegraphics[width=0.74\textwidth]{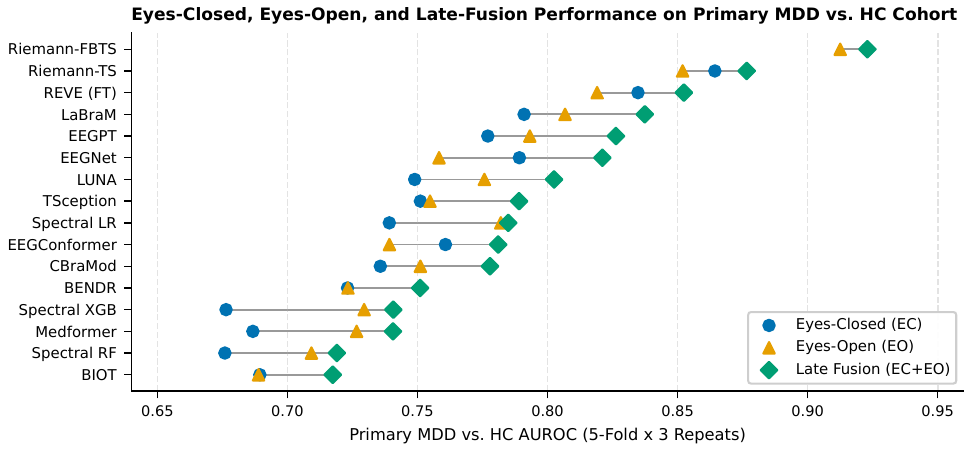}
\caption{Comparison of eyes-closed (EC), eyes-open (EO), and equal-weight late-fusion (EC+EO) AUROC on primary MDD vs. HC ($N=344$, 15 folds).}
\label{fig:s1}
\end{figure*}

Table~\ref{tab:s2} reports all 29 internal eyes-closed configurations across the eight TDBRAIN release 3.1 cohorts. Fig.~\ref{fig:s1} and Table~\ref{tab:s3} compare EC, EO, and equal-weight late probability fusion (EC+EO) on primary MDD vs. HC ($N=344$), reporting $\Delta_{\text{best}}$ (fusion minus the better single condition) alongside both $p_{\text{EC}}$ and $p_{\text{EO}}$: while fusion exceeded EC alone for several foundation models, improvements over EO alone were smaller and frequently non-significant.

\begin{table*}[!p]
\centering
\caption{Primary MDD vs. HC Eyes-Closed (EC), Eyes-Open (EO), and Late-Fusion (EC+EO) AUROC ($N=344$, 15 Folds)}
\label{tab:s3}
\setlength{\tabcolsep}{2.2pt}
\renewcommand{\arraystretch}{0.94}
\scriptsize
\begin{tabular}{@{}lcccccc|lcccccc@{}}
\toprule
Model & EC & EO & Fusion & $\Delta_{\text{best}}$ & $p_{\text{EC}}$ & $p_{\text{EO}}$ & Model & EC & EO & Fusion & $\Delta_{\text{best}}$ & $p_{\text{EC}}$ & $p_{\text{EO}}$ \\
\midrule
Riemann-FBTS & 0.923 & 0.913 & 0.923$\pm$0.026 & +0.000 & 0.990 & 0.084 & EEGConformer & 0.761 & 0.739 & 0.781$\pm$0.046 & +0.020 & 0.267 & 0.038 \\
Riem.-FBTS (dec.) & 0.912 & 0.900 & 0.915$\pm$0.031 & +0.003 & 0.691 & 0.017 & Spectral LR (dec.) & 0.734 & 0.773 & 0.779$\pm$0.041 & +0.007 & 0.004 & 0.538 \\
Riemann-TS & 0.864 & 0.852 & 0.877$\pm$0.027 & +0.012 & 0.095 & 0.036 & CBraMod & 0.736 & 0.751 & 0.778$\pm$0.047 & +0.027 & 0.014 & 0.086 \\
Riem.-TS (dec.) & 0.855 & 0.839 & 0.863$\pm$0.026 & +0.008 & 0.266 & 0.040 & BENDR & 0.723 & 0.723 & 0.751$\pm$0.066 & +0.028 & 0.028 & 0.207 \\
REVE (FT) & 0.835 & 0.819 & 0.852$\pm$0.051 & +0.018 & 0.112 & 0.028 & Spectral XGB & 0.676 & 0.730 & 0.741$\pm$0.054 & +0.011 & 0.005 & 0.411 \\
LaBraM & 0.791 & 0.807 & 0.837$\pm$0.051 & +0.031 & $<10^{-3}$ & 0.067 & Medformer & 0.687 & 0.727 & 0.741$\pm$0.059 & +0.014 & 0.005 & 0.488 \\
EEGPT & 0.777 & 0.793 & 0.826$\pm$0.034 & +0.033 & 0.010 & 0.190 & Spectral XGB (dec.) & 0.706 & 0.688 & 0.731$\pm$0.047 & +0.025 & 0.341 & 0.109 \\
EEGNet & 0.789 & 0.758 & 0.821$\pm$0.053 & +0.032 & 0.248 & 0.028 & Spectral RF & 0.676 & 0.709 & 0.719$\pm$0.042 & +0.010 & 0.025 & 0.586 \\
LUNA & 0.749 & 0.776 & 0.803$\pm$0.057 & +0.027 & 0.003 & 0.198 & BIOT & 0.689 & 0.689 & 0.717$\pm$0.052 & +0.028 & 0.134 & 0.183 \\
TSception & 0.751 & 0.755 & 0.789$\pm$0.047 & +0.034 & 0.037 & 0.228 & Spectral RF (dec.) & 0.676 & 0.684 & 0.705$\pm$0.055 & +0.022 & 0.117 & 0.390 \\
Spectral LR & 0.739 & 0.782 & 0.785$\pm$0.043 & +0.003 & 0.002 & 0.835 & & & & & & & \\
\bottomrule
\multicolumn{14}{l}{\scriptsize $\Delta_{\text{best}} = \text{Fusion} - \max(\text{EC}, \text{EO})$; $p_{\text{EC}}$ and $p_{\text{EO}}$ are Nadeau--Bengio corrected two-sided $p$-values comparing Fusion against EC and EO.}
\end{tabular}
\end{table*}

\newpage
\section{Control-Cohort Provenance and Within-Clinic Confound Tests}
Table~\ref{tab:s4} details control-cohort provenance stratification on primary ($N=344$) and matched ($N=240$) MDD vs. HC. Table~\ref{tab:s5} reports pooled out-of-fold AUROC (computed after averaging subject probabilities across repeats, which differs slightly from 15-fold mean AUROC in Table~S2), signed logistic regression coefficients ($\beta_{\text{EEG}}$), and exploratory unadjusted 1-df age/sex LRTs across all four within-clinic tasks. None of the exploratory LRTs survive Holm correction across 21 models; on rTMS outcomes, the three nominally significant entries (CBraMod $p=0.040$, Spectral LR $p=0.015$, BENDR $p=0.007$) carry negative coefficients reflecting inverted AUROCs ($<0.46$).

\begin{table*}[!p]
\centering
\caption{Control-Cohort Provenance Stratification on Primary ($N=344$) and Age-/Sex-Matched ($N=240$) MDD vs. HC Eyes-Closed Predictions}
\label{tab:s4}
\setlength{\tabcolsep}{3.4pt}
\renewcommand{\arraystretch}{0.95}
\scriptsize
\begin{tabular}{@{}lcccc|ccc@{}}
\toprule
& \multicolumn{4}{c|}{\textbf{Primary MDD vs. HC ($n_{\text{orig}}=47, n_{3.1}=128$)}} & \multicolumn{3}{c}{\textbf{Matched MDD vs. HC ($n_{\text{orig}}=26, n_{3.1}=94$)}} \\
Model & vs. Orig. HC & vs. 3.1 HC & Within-HC & Age-Adj. LRT $\chi^2$ ($p$) & vs. Orig. HC & vs. 3.1 HC & Within-HC ($p$) \\
\midrule
Riemann-FBTS & 0.792 & 0.971 & 0.805 & 73.7 ($<10^{-4}$) & 0.714 & 0.971 & 0.877 ($<10^{-4}$) \\
Riemann-FBTS (deconf) & 0.768 & 0.971 & 0.863 & 71.1 ($<10^{-4}$) & 0.712 & 0.969 & 0.858 ($<10^{-4}$) \\
Riemann-TS & 0.718 & 0.928 & 0.802 & 62.1 ($<10^{-4}$) & 0.653 & 0.914 & 0.814 ($<10^{-4}$) \\
REVE (LP) & 0.742 & 0.898 & 0.721 & 33.6 ($<10^{-4}$) & 0.634 & 0.834 & 0.716 ($<10^{-4}$) \\
REVE (FT) & 0.731 & 0.897 & 0.742 & 37.8 ($<10^{-4}$) & 0.639 & 0.868 & 0.761 ($<10^{-4}$) \\
EEGNet & 0.746 & 0.890 & 0.738 & 37.2 ($<10^{-4}$) & 0.567 & 0.812 & 0.699 ($<10^{-3}$) \\
LaBraM & 0.675 & 0.861 & 0.725 & 40.4 ($<10^{-4}$) & 0.645 & 0.802 & 0.693 ($<10^{-4}$) \\
EEGPT & 0.683 & 0.841 & 0.694 & 26.9 ($<10^{-4}$) & 0.628 & 0.794 & 0.660 (0.002) \\
EEGConformer & 0.725 & 0.818 & 0.650 & 16.6 ($<10^{-4}$) & 0.622 & 0.748 & 0.609 (0.016) \\
TSception & 0.682 & 0.822 & 0.686 & 23.8 ($<10^{-4}$) & 0.629 & 0.768 & 0.616 (0.010) \\
CBraMod & 0.709 & 0.793 & 0.607 & 8.5 (0.003) & 0.522 & 0.706 & 0.678 (0.001) \\
LUNA & 0.726 & 0.787 & 0.598 & 18.2 ($<10^{-4}$) & 0.697 & 0.700 & 0.521 (0.120) \\
BENDR & 0.706 & 0.773 & 0.591 & 8.1 (0.004) & 0.678 & 0.763 & 0.610 (0.216) \\
BIOT & 0.659 & 0.725 & 0.570 & 11.1 (0.001) & 0.578 & 0.697 & 0.587 (0.004) \\
Spectral LR & 0.646 & 0.776 & 0.647 & 15.0 ($<10^{-3}$) & 0.666 & 0.724 & 0.579 (0.170) \\
Spectral RF & 0.626 & 0.699 & 0.561 & 7.4 (0.006) & 0.654 & 0.662 & 0.526 (0.342) \\
Age + Sex & 0.785 & 0.543 & 0.257 & 0.3 (0.575) & 0.486 & 0.430 & 0.448 (0.299) \\
\bottomrule
\end{tabular}
\end{table*}

\begin{table*}[!p]
\centering
\caption{Within-Clinic Confound Analysis: Pooled Out-of-Fold AUROC, Signed $\beta_{\text{EEG}}$, and Exploratory Unadjusted LRT ($\chi^2, p$)}
\label{tab:s5}
\setlength{\tabcolsep}{2.8pt}
\renewcommand{\arraystretch}{0.95}
\scriptsize
\begin{tabular}{@{}lcccc@{}}
\toprule
Model & MDD vs. ADHD ($N=176$) & MDD vs. Other ($N=302$) & rTMS Response ($N=167$) & rTMS Remission ($N=167$) \\
 & AUROC ($\beta$, $\chi^2$, $p$) & AUROC ($\beta$, $\chi^2$, $p$) & AUROC ($\beta$, $\chi^2$, $p$) & AUROC ($\beta$, $\chi^2$, $p$) \\
\midrule
Riemann-FBTS & 0.541 (+0.07, 0.05, 0.829) & 0.499 ($-$0.05, 0.10, 0.748) & 0.486 ($-$0.20, 1.88, 0.170) & 0.487 ($-$0.03, 0.02, 0.881) \\
Riemann-TS & 0.551 (+0.14, 0.44, 0.509) & 0.484 ($-$0.12, 0.63, 0.426) & 0.452 ($-$0.42, 3.32, 0.069) & 0.453 ($-$0.35, 0.80, 0.371) \\
REVE (FT) & 0.479 ($-$0.05, 0.74, 0.389) & 0.516 (+0.04, 1.04, 0.309) & 0.498 ($-$0.00, 0.01, 0.941) & 0.442 ($-$0.13, 3.50, 0.061) \\
LaBraM & 0.524 (+0.01, 0.01, 0.921) & 0.538 (+0.09, 2.33, 0.127) & 0.509 ($-$0.08, 0.59, 0.443) & 0.481 ($-$0.09, 0.67, 0.415) \\
EEGPT & 0.504 ($-$0.01, 0.01, 0.928) & 0.581 (+0.30, 6.55, 0.011) & 0.585 (+0.16, 3.05, 0.081) & 0.458 ($-$0.26, 2.85, 0.092) \\
LUNA & 0.490 ($-$0.18, 0.62, 0.431) & 0.538 (+0.15, 1.29, 0.256) & 0.491 ($-$0.02, 0.01, 0.908) & 0.468 ($-$0.16, 0.85, 0.356) \\
CBraMod & 0.532 (+0.20, 1.15, 0.284) & 0.521 (+0.08, 0.38, 0.540) & 0.444 ($-$0.44, 4.21, 0.040) & 0.469 ($-$0.13, 0.37, 0.543) \\
BENDR & 0.481 ($-$0.20, 0.71, 0.399) & 0.513 (+0.08, 0.31, 0.580) & 0.517 ($-$0.01, 0.01, 0.942) & 0.455 ($-$0.85, 7.37, 0.007) \\
BIOT & 0.467 ($-$0.16, 1.18, 0.277) & 0.464 ($-$0.22, 2.50, 0.114) & 0.488 ($-$0.22, 2.04, 0.154) & 0.443 ($-$0.29, 2.21, 0.137) \\
EEGNet & 0.524 (+0.12, 0.44, 0.507) & 0.539 (+0.23, 1.56, 0.212) & 0.482 ($-$0.08, 0.08, 0.772) & 0.484 ($-$0.31, 1.61, 0.205) \\
EEGConformer & 0.463 ($-$0.21, 2.02, 0.156) & 0.541 (+0.17, 3.25, 0.072) & 0.489 ($-$0.09, 0.79, 0.374) & 0.473 ($-$0.19, 1.37, 0.241) \\
TSception & 0.552 (+0.15, 1.03, 0.310) & 0.534 (+0.10, 0.58, 0.447) & 0.466 ($-$0.14, 1.24, 0.266) & 0.482 ($-$0.14, 1.10, 0.293) \\
Medformer & 0.479 ($-$0.17, 1.06, 0.304) & 0.526 (+0.11, 0.64, 0.422) & 0.475 ($-$0.10, 0.58, 0.447) & 0.500 (+0.04, 0.07, 0.794) \\
Spectral LR & 0.513 ($-$0.01, 0.00, 0.975) & 0.550 (+0.22, 1.60, 0.206) & 0.433 ($-$0.62, 5.97, 0.015) & 0.421 ($-$0.59, 3.54, 0.060) \\
Spectral RF & 0.506 (+0.07, 0.04, 0.849) & 0.565 (+0.58, 4.07, 0.044) & 0.471 ($-$0.43, 0.89, 0.346) & 0.487 ($-$0.15, 0.13, 0.714) \\
Spectral XGB & 0.477 ($-$0.07, 0.15, 0.696) & 0.554 (+0.50, 4.53, 0.033) & 0.443 ($-$0.42, 3.14, 0.077) & 0.480 ($-$0.17, 0.31, 0.575) \\
\bottomrule
\multicolumn{5}{p{17.2cm}}{\scriptsize Exploratory unadjusted $p$-values; none survive Holm correction across 21 models. Negative $\beta$ on rTMS indicates inverse association (AUROC $<0.46$). Repeat-averaged subject-level 95\% bootstrap CIs (5,000 resamples) for representative models: \textit{MDD vs. ADHD}: Riem.-FBTS 0.517 [0.433, 0.600], LaBraM 0.527 [0.443, 0.608], EEGPT 0.496 [0.413, 0.577], REVE-FT 0.483 [0.396, 0.568]; \textit{MDD vs. Other}: Riem.-FBTS 0.508 [0.443, 0.573], LaBraM 0.550 [0.485, 0.618], EEGPT 0.599 [0.539, 0.662], REVE-FT 0.516 [0.450, 0.584]; \textit{rTMS Resp.}: Riem.-FBTS 0.474 [0.383, 0.559], LaBraM 0.522 [0.435, 0.607], EEGPT 0.602 [0.514, 0.691], REVE-FT 0.515 [0.430, 0.601]; \textit{rTMS Remit.}: Riem.-FBTS 0.491 [0.408, 0.577], LaBraM 0.469 [0.384, 0.562], EEGPT 0.453 [0.367, 0.536], REVE-FT 0.422 [0.340, 0.508].}
\end{tabular}
\end{table*}

\section{Calibration, External Fold Metrics, and Validation Results}
\begin{figure*}[!p]
\centering
\includegraphics[width=0.86\textwidth]{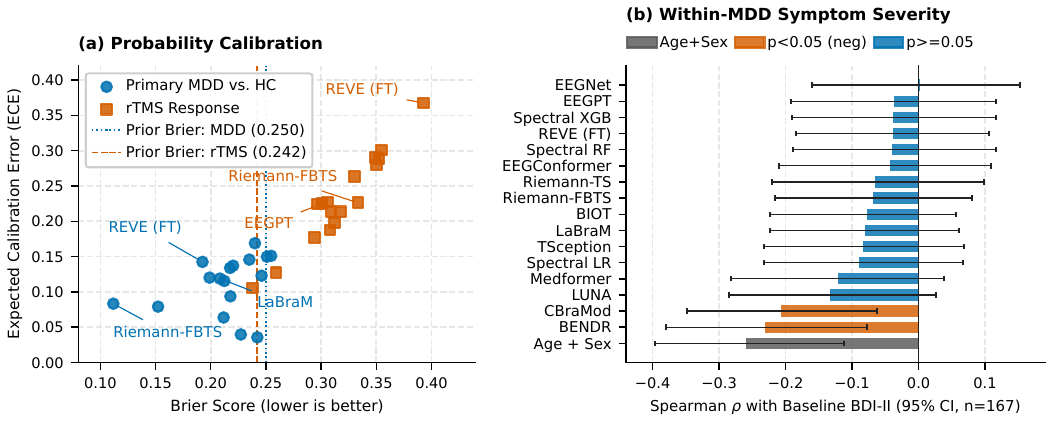}
\caption{(a) Brier score vs. 10-bin ECE contrasting primary MDD vs. HC (blue circles; prior Brier 0.250) and rTMS response (orange squares; prior Brier 0.242). (b) Spearman rank correlations (95\% subject-bootstrap CIs; bar colors reflect unadjusted two-sided $p<0.05$) between out-of-fold MDD probabilities and baseline BDI-II severity ($n=167$).}
\label{fig:s2}
\end{figure*}

Fig.~\ref{fig:s2} displays probability calibration (with prevalence-based prior Brier lines: 0.250 MDD vs. HC; 0.242 rTMS response) and baseline BDI-II correlations with 95\% bootstrap CIs (bar colors denote unadjusted two-sided $p<0.05$). Table~\ref{tab:s6} lists five-fold mean $\pm$ SD external AUROCs and balanced accuracies. Tables~S7A--S7D present full numerical outputs for provenance-controlled retraining (both 3-subsample mean and ensemble estimators with Holm-adjusted paired CIs), trace-normalized Riemannian external transfer, exploratory Fold-0 gain perturbations, strictly nested rTMS clinical stacking with paired 95\% CIs, and Holm-adjusted paired three-site external bootstrap comparisons.

\begin{table*}[!p]
\centering
\caption{External 19-Channel Transfer: Five-Fold Mean $\pm$ SD AUROC and Ensemble Balanced Accuracy (in Parentheses)}
\label{tab:s6}
\setlength{\tabcolsep}{3.8pt}
\renewcommand{\arraystretch}{0.95}
\scriptsize
\begin{tabular}{@{}lcccc@{}}
\toprule
Model & TDBRAIN 19-ch CV ($N=344$) & Malaysia / Mumtaz ($N=58$) & China / MODMA ($N=53$) & USA / \texttt{ds003478} ($N=121$) \\
\midrule
LaBraM & 0.769 $\pm$ 0.057 (0.655) & 0.656 $\pm$ 0.113 (0.644) & 0.583 $\pm$ 0.069 (0.566) & 0.598 $\pm$ 0.047 (0.509) \\
EEGPT & 0.779 $\pm$ 0.052 (0.670) & 0.645 $\pm$ 0.037 (0.585) & 0.489 $\pm$ 0.047 (0.515) & 0.528 $\pm$ 0.074 (0.517) \\
REVE (LP) & 0.841 $\pm$ 0.036 (0.764) & 0.528 $\pm$ 0.119 (0.526) & 0.595 $\pm$ 0.043 (0.560) & 0.521 $\pm$ 0.025 (0.463) \\
REVE (FT) & 0.823 $\pm$ 0.032 (0.767) & 0.562 $\pm$ 0.138 (0.558) & 0.551 $\pm$ 0.027 (0.552) & 0.491 $\pm$ 0.050 (0.479) \\
CBraMod & 0.680 $\pm$ 0.083 (0.625) & 0.328 $\pm$ 0.063 (0.293) & 0.577 $\pm$ 0.038 (0.522) & 0.605 $\pm$ 0.038 (0.626) \\
Spectral LR & 0.715 $\pm$ 0.034 (0.639) & 0.288 $\pm$ 0.071 (0.368) & 0.582 $\pm$ 0.019 (0.570) & 0.566 $\pm$ 0.025 (0.546) \\
Riemann-TS+Rec. & 0.821 $\pm$ 0.037 (0.741) & 0.454 $\pm$ 0.078 (0.483) & 0.422 $\pm$ 0.017 (0.422) & 0.510 $\pm$ 0.016 (0.505) \\
Riemann-TS & 0.821 $\pm$ 0.037 (0.741) & 0.466 $\pm$ 0.082 (0.529) & 0.403 $\pm$ 0.019 (0.459) & 0.475 $\pm$ 0.013 (0.487) \\
EEGConformer & 0.748 $\pm$ 0.077 (0.691) & 0.440 $\pm$ 0.229 (0.435) & 0.496 $\pm$ 0.057 (0.532) & 0.540 $\pm$ 0.049 (0.532) \\
LUNA & 0.712 $\pm$ 0.057 (0.644) & 0.301 $\pm$ 0.145 (0.530) & 0.502 $\pm$ 0.058 (0.491) & 0.467 $\pm$ 0.091 (0.475) \\
EEGNet & 0.686 $\pm$ 0.131 (0.654) & 0.299 $\pm$ 0.164 (0.250) & 0.498 $\pm$ 0.013 (0.502) & 0.588 $\pm$ 0.029 (0.553) \\
Riemann-FBTS+Rec. & 0.886 $\pm$ 0.018 (0.808) & 0.277 $\pm$ 0.046 (0.296) & 0.426 $\pm$ 0.007 (0.415) & 0.538 $\pm$ 0.014 (0.525) \\
Riemann-FBTS & 0.886 $\pm$ 0.018 (0.808) & 0.309 $\pm$ 0.065 (0.412) & 0.420 $\pm$ 0.015 (0.486) & 0.511 $\pm$ 0.015 (0.459) \\
\bottomrule
\end{tabular}
\end{table*}

\begin{table*}[!p]
\centering
\caption{Targeted Validation Experiments: (A) Size-Matched Provenance Retraining, (B1) Trace-Normalized External Transfer, (B2) Exploratory Fold-0 Gain Perturbations, (C) Strictly Nested rTMS Stacking With Paired CIs, and (D) Paired Three-Site External Bootstrap}
\label{tab:s7}
\setlength{\tabcolsep}{3.4pt}
\renewcommand{\arraystretch}{0.94}
\scriptsize
\begin{tabular}{@{}lccccccc@{}}
\toprule
\multicolumn{8}{c}{\textbf{Table S7A. Provenance-Controlled Retraining ($N=216$: 169 MDD + 47 Orig. HC vs. 47 V3.1 HC, Both V3.1 Estimators)}} \\
Model (Orig. / V3.1) & Int. 19-ch CV & Malaysia & China & USA & 3-Site Mean (SD)* & V3.1 Ens.$^\dagger$ & Paired $\Delta_{\text{Ens}}$ [95\% CI] ($p$ / $p_{\text{Holm}}$) \\
\midrule
REVE-LP & 0.707 / 0.816 & 0.812 / 0.284 & 0.644 / 0.587 & 0.527 / 0.478 & 0.661 / 0.450 (0.018) & 0.449 & +0.212 [+0.132, +0.293] ($<0.0004$ / $<0.002$) \\
LaBraM & 0.684 / 0.738 & 0.865 / 0.616 & 0.547 / 0.571 & 0.562 / 0.512 & 0.658 / 0.566 (0.094) & 0.583 & +0.075 [$-$0.020, +0.171] (0.114 / 0.114) \\
EEGNet & 0.637 / 0.708 & 0.783 / 0.238 & 0.445 / 0.562 & 0.544 / 0.574 & 0.591 / 0.458 (0.047) & 0.446 & +0.145 [+0.062, +0.227] (0.0004 / 0.002) \\
Spectral LR & 0.599 / 0.698 & 0.442 / 0.229 & 0.569 / 0.558 & 0.645 / 0.523 & 0.552 / 0.437 (0.045) & 0.453 & +0.099 [+0.019, +0.183] (0.016 / 0.033) \\
Riemann-FBTS & 0.752 / 0.911 & 0.651 / 0.237 & 0.389 / 0.452 & 0.549 / 0.470 & 0.530 / 0.386 (0.027) & 0.375 & +0.155 [+0.079, +0.228] ($<0.0004$ / $<0.002$) \\
\bottomrule
\multicolumn{8}{p{17.2cm}}{\scriptsize *Mean (SD) of the three per-subsample external AUROCs ($\frac{1}{3}\sum_s \text{AUC}(y,p_s)$). $^\dagger$AUROC of probability-averaged 3-subsample V3.1 ensemble ($\text{AUC}(y,\frac{1}{3}\sum_s p_s)$); $\Delta_{\text{Ens}} = \text{Orig.} - \text{V3.1 Ens.}$ exactly; 5,000 stratified subject resamples, Holm-adjusted across 5 models.}
\end{tabular}

\vspace{3pt}
\begin{tabular}{@{}lccccc|lccccc@{}}
\toprule
\multicolumn{6}{c|}{\textbf{Table S7B1. Trace-Normalized Riemannian External Transfer}} & \multicolumn{6}{c}{\textbf{Table S7B2. Exploratory Fold-0 Gain Perturbations (TDBRAIN)}} \\
Model ($\tilde{C}=C/\text{tr}(C)$) & TDB & MY & CN & US & Mean & Model & Base & $a=0.5$ & $a=2.0$ & Asym.* & $\Delta_{\text{Asym}}$ \\
\midrule
Riem-FBTS TN & 0.897 & 0.196 & 0.409 & 0.490 & 0.365 & Spectral LR & 0.747 & 0.747 & 0.747 & 0.513 & $-$0.234 \\
Riem-FBTS TN+Rec. & 0.897 & 0.188 & 0.427 & 0.510 & 0.375 & EEGNet & 0.769 & 0.761 & 0.762 & 0.683 & $-$0.086 \\
Riem-TS TN & 0.803 & 0.321 & 0.394 & 0.433 & 0.383 & Riemann-FBTS & 0.902 & 0.902 & 0.902 & 0.831 & $-$0.071 \\
Riem-TS TN+Rec. & 0.803 & 0.285 & 0.418 & 0.460 & 0.388 & LaBraM & 0.755 & 0.774 & 0.770 & 0.722 & $-$0.033 \\
\multicolumn{6}{l|}{\scriptsize *Asymmetric class gain shift on Fold-0 test windows:} & REVE-FT / LP & 0.841/0.873 & 0.841/0.873 & 0.841/0.873 & 0.841/0.873 & 0.000 \\
\multicolumn{6}{l|}{\scriptsize $a_{\text{MDD}}=0.5, a_{\text{HC}}=1.0$ (applied prior to feature extraction).} & Riem-FBTS TN & 0.906 & 0.906 & 0.906 & 0.906 & 0.000 \\
\bottomrule
\end{tabular}

\vspace{3pt}
\begin{tabular}{@{}lcccc@{}}
\toprule
\multicolumn{5}{c}{\textbf{Table S7C. Strictly Nested Inner-Cross-Fitted rTMS Clinical + EEG Stacking (15-Fold Mean $\pm$ SD; Pooled Paired $\Delta$ [95\% CI] vs. Clin.)}} \\
Feature Set & Response Mean $\pm$ SD & Resp. Pooled $\Delta$ [95\% CI] ($p$) & Remission Mean $\pm$ SD & Rem. Pooled $\Delta$ [95\% CI] ($p$) \\
\midrule
Age + Sex & 0.638 $\pm$ 0.057 & --- & 0.570 $\pm$ 0.030 & --- \\
Age + Sex + BDI$_{\text{pre}}$ (Clin.) & 0.672 $\pm$ 0.061 & reference (pooled 0.665) & 0.703 $\pm$ 0.106 & reference (pooled 0.704) \\
Clin. + LaBraM (LP) & 0.668 $\pm$ 0.064 & +0.002 [$-$0.011, +0.016] (0.77) & 0.702 $\pm$ 0.104 & $-$0.005 [$-$0.014, +0.003] (0.22) \\
Clin. + EEGPT (LP) & 0.656 $\pm$ 0.060 & $-$0.009 [$-$0.025, +0.007] (0.26) & 0.694 $\pm$ 0.110 & $-$0.013 [$-$0.043, +0.017] (0.40) \\
Clin. + REVE (LP) & 0.658 $\pm$ 0.066 & $-$0.013 [$-$0.028, $-$0.000] (0.049) & 0.685 $\pm$ 0.110 & $-$0.024 [$-$0.052, +0.003] (0.09) \\
Clin. + EEGNet & 0.674 $\pm$ 0.062 & +0.010 [$-$0.012, +0.032] (0.40) & 0.684 $\pm$ 0.106 & $-$0.019 [$-$0.053, +0.014] (0.27) \\
Clin. + Riemann-FBTS & 0.664 $\pm$ 0.068 & +0.003 [$-$0.017, +0.022] (0.81) & 0.694 $\pm$ 0.092 & $-$0.006 [$-$0.024, +0.012] (0.53) \\
Clin. + Spectral LR & 0.647 $\pm$ 0.093 & $-$0.038 [$-$0.068, $-$0.010] (0.005) & 0.703 $\pm$ 0.102 & +0.003 [$-$0.012, +0.020] (0.67) \\
\bottomrule
\multicolumn{5}{p{17.2cm}}{\scriptsize Training-fold EEG logits generated strictly via inner cross-fitting inside each outer training partition (zero access to outer-test subjects); two-sided unadjusted bootstrap $p$-values (5,000 resamples). No model yields a statistically supported positive gain on either endpoint.}
\end{tabular}

\vspace{3pt}
\begin{tabular}{@{}lcc|lcc@{}}
\toprule
\multicolumn{6}{c}{\textbf{Table S7D. Paired Three-Site External Bootstrap $\Delta$AUROC (5,000 Stratified Subject Resamples; Unadjusted $p$ / $p_{\text{Holm}}$)}} \\
Pairwise Comparison & $\Delta$AUROC [95\% CI] & $p$ / $p_{\text{Holm}}$ & Pairwise Comparison & $\Delta$AUROC [95\% CI] & $p$ / $p_{\text{Holm}}$ \\
\midrule
LaBraM vs. Riemann-FBTS & +0.237 [+0.138, +0.333] & $<0.0004$ / $<0.003$ & LaBraM vs. EEGPT & +0.079 [+0.006, +0.155] & 0.033 / 0.133 \\
LaBraM vs. Riemann-FBTS+Rec. & +0.228 [+0.128, +0.325] & $<0.0004$ / $<0.003$ & LaBraM vs. REVE-LP & +0.082 [$-$0.0003, +0.1677] & 0.052 / 0.155 \\
LaBraM vs. EEGNet & +0.220 [+0.129, +0.310] & $<0.0004$ / $<0.003$ & REVE-LP vs. REVE-FT & +0.037 [$-$0.017, +0.091] & 0.195 / 0.390 \\
LaBraM vs. Spectral LR & +0.157 [+0.054, +0.254] & 0.0016 / 0.008 & Riem-FBTS+Rec. vs. FBTS & +0.009 [$-$0.011, +0.031] & 0.352 / 0.390 \\
\bottomrule
\multicolumn{6}{l}{\scriptsize Conditional on fitted models and observed target cohorts; two-sided $p = 2\min(\Pr(\Delta^*\le 0),\Pr(\Delta^*\ge 0))$, Holm-adjusted across all 8 comparisons.}
\end{tabular}
\end{table*}

\end{document}